\documentclass[twocolumn]{aastex701}
\usepackage{amsmath}
\begin{document}
\suppressAffiliations

\title{Galaxy Evolution Across Cluster, Filament, and Field Environments in COSMOS-Web:\\ Star Formation, Mass Assembly, and the Role of Filaments in Quenching}

\shorttitle{Galaxy Evolution Across the Cosmic Web in COSMOS-Web}
\shortauthors{Hatamnia et al.}
\submitjournal{ApJ}

\correspondingauthor{Hossein Hatamnia}
\email{hossein.hatamnia@email.ucr.edu}
\author[0009-0007-3673-4523]{Hossein Hatamnia}
\affiliation{Department of Physics and Astronomy, University of California, Riverside, 900 University Avenue, Riverside, CA 92521, USA}
\affiliation{Observatories of the Carnegie Institution for Science, 813 Santa Barbara St., Pasadena, CA 91101, USA}
\email{hossein.hatamnia@email.ucr.edu}

\author[0000-0001-5846-4404]{Bahram Mobasher}
\affiliation{Department of Physics and Astronomy, University of California, Riverside, 900 University Avenue, Riverside, CA 92521, USA}
\email{bahram.mobasher@ucr.edu}

\author[0000-0001-7769-8660]{Andrew B. Newman}
\affiliation{Observatories of the Carnegie Institution for Science, 813 Santa Barbara St., Pasadena, CA 91101, USA}
\email{anewman@carnegiescience.edu}

\author[0000-0003-0749-4667]{Sina Taamoli}
\affiliation{Department of Physics and Astronomy, University of California, Riverside, 900 University Avenue, Riverside, CA 92521, USA}
\email{sina.taamoli@email.ucr.edu}

\author[0009-0005-3133-1157]{Greta Toni}
\email{greta.toni4@unibo.it}
\affiliation{University of Bologna - Department of Physics and Astronomy “Augusto Righi” (DIFA), Via Gobetti 93/2, I-40129 Bologna, Italy}
\affiliation{INAF- Osservatorio di Astrofisica e Scienza dello Spazio, Via Gobetti 93/3, I-40129, Bologna, Italy}
\affiliation{Zentrum f\"{u}r Astronomie, Universit\"{a}t Heidelberg, Philosophenweg 12, D-69120, Heidelberg, Germany}

\author[0009-0000-7385-3539]{Mark J. Achenbach}
\email{}
\affiliation{Department of Physics and Astronomy, University of Hawaii at Manoa, 2505 Correa Rd, Honolulu, HI 96822, USA}

\author[0000-0003-3596-8794]{Hollis B. Akins}
\email{hollis.akins@gmail.com}
\altaffiliation{NSF Graduate Research Fellow}
\affiliation{Department of Astronomy, The University of Texas at Austin, Austin, TX 78712, USA}
\affiliation{Cosmic Frontier Center, The University of Texas at Austin, Austin, TX 78712, USA}

\author[0000-0002-0245-6365]{Malte Brinch}
\email{malte.brinch@uv.cl}
\affiliation{Instituto de Física y Astronomía, Universidad de Valparaíso, Avda. Gran Breta\~{n}a 1111, Valparaíso, Chile}
\affiliation{Millennium Nucleus for Galaxies (MINGAL)}

\author[0000-0002-0930-6466]{Caitlin M. Casey}
\email{cmcasey@ucsb.edu}
\affiliation{Department of Physics, University of California, Santa Barbara, Santa Barbara, CA 93106, USA}
\affiliation{Cosmic Dawn Center (DAWN), Denmark}

\author[0000-0003-3691-937X]{Nima Chartab}
\email{nchartab@ipac.caltech.edu}
\affiliation{Caltech/IPAC, MS 314-6, 1200 E. California Blvd. Pasadena, CA 91125, USA}

\author[0000-0001-8551-071X]{Yingjie Cheng}
\email{yingjiec@uw.edu}
\affiliation{Department of Astronomy, University of Washington, Seattle, WA 98195, USA}
\affiliation{University of Massachusetts Amherst, 710 North Pleasant Street, Amherst, MA 01003-9305, USA}

\author[0000-0003-4761-2197]{Nicole E. Drakos}
\email{ndrakos@hawaii.edu}
\affiliation{Department of Physics and Astronomy, University of Hawaii, Hilo, 200 W Kawili St, Hilo, HI 96720, USA}

\author[0000-0002-9382-9832]{Andreas L. Faisst}
\email{afaisst@caltech.edu}
\affiliation{Caltech/IPAC, MS 314-6, 1200 E. California Blvd. Pasadena, CA 91125, USA}

\author[0009-0003-2158-1246]{Finn Giddings}
\email{}
\affiliation{Institute for Astronomy, University of Hawai'i at Manoa, 2680 Woodlawn Drive, Honolulu, HI 96822, USA}

\author[0000-0003-0129-2079]{Santosh Harish}
\email{harish.santosh@gmail.com}
\affiliation{Space Telescope Science Institute, 3700 San Martin Dr., Baltimore, MD 21218, USA}
\affiliation{Laboratory for Multiwavelength Astrophysics, School of Physics and Astronomy, Rochester Institute of Technology, 84 Lomb Memorial Drive, Rochester, NY 14623, USA}

\author[0009-0006-2259-7663]{Lauren Henson}
\email{}
\affiliation{Department of Physics and Astronomy, University of California, Riverside, 900 University Avenue, Riverside, CA 92521, USA}
\affiliation{Observatories of the Carnegie Institution for Science, 813 Santa Barbara St., Pasadena, CA 91101, USA}

\author[0000-0001-9187-3605]{Jeyhan S. Kartaltepe}
\email{jeyhan@astro.rit.edu}
\affiliation{Laboratory for Multiwavelength Astrophysics, School of Physics and Astronomy, Rochester Institute of Technology, 84 Lomb Memorial Drive, Rochester, NY 14623, USA}

\author[0000-0002-0322-6131]{Ronaldo Laishram}
\email{}
\affiliation{National Astronomical Observatory of Japan, 2-21-1 Osawa, Mitaka, Tokyo 181-8588, Japan}

\author[0000-0001-9189-7818]{Crystal L. Martin}
\email{cmartin@ucsb.edu}
\affiliation{Department of Physics, University of California, Santa Barbara, Santa Barbara, CA 93106, USA}

\author[0000-0002-9489-7765]{Henry Joy McCracken}
\email{hjmcc@iap.fr}
\affiliation{Institut d'Astrophysique de Paris, UMR 7095, CNRS, and Sorbonne Universit\'{e}, 98 bis boulevard Arago, F-75014 Paris, France}

\author[0000-0002-3473-6716]{Lauro Moscardini}
\email{lauro.moscardini@unibo.it}
\affiliation{University of Bologna - Department of Physics and Astronomy “Augusto Righi” (DIFA), Via Gobetti 93/2, I-40129 Bologna, Italy}
\affiliation{INAF- Osservatorio di Astrofisica e Scienza dello Spazio, Via Gobetti 93/3, I-40129, Bologna, Italy}
\affiliation{INFN- Sezione di Bologna, Viale Berti Pichat 6/2, I-40127 Bologna, Italy}

\author[0000-0003-2397-0360]{Louise Paquereau}
\email{louise.paquereau@chalmers.se}
\affiliation{Department of Physics and Astronomy, Chalmers University of Technology, SE-412 96 Gothenburg, Sweden}

\author[0000-0003-2716-8332]{Rasha M. Samir}
\email{rasha.samir@nriag.sci.eg}
\affiliation{Department of Astronomy, National Research Institute of Astronomy and Geophysics (NRIAG), Cairo, 11421, Egypt}

\author[0000-0002-1233-9998]{David B. Sanders}
\email{}
\affiliation{Institute for Astronomy, University of Hawai'i at Manoa, 2680 Woodlawn Drive, Honolulu, HI 96822, USA}

\author[0000-0002-0438-3323]{Nick Scoville}
\email{}
\affiliation{Astronomy Department, California Institute of Technology, 1200 E. California Blvd, Pasadena, CA 91125, USA}

\author[0000-0002-7087-0701]{Marko Shuntov}
\email{marko.shuntov@nbi.ku.dk}
\affiliation{Cosmic Dawn Center (DAWN), Denmark}
\affiliation{Niels Bohr Institute, University of Copenhagen, Jagtvej 128, DK-2200, Copenhagen, Denmark}
\affiliation{University of Geneva, 24 rue du Général-Dufour, 1211 Genève 4, Switzerland}

\author[0000-0003-3631-7176]{Sune Toft}
\email{sune@nbi.ku.dk}
\affiliation{Cosmic Dawn Center (DAWN), Denmark}
\affiliation{Niels Bohr Institute, University of Copenhagen, Jagtvej 128, DK-2200, Copenhagen, Denmark}

\author[0000-0003-1614-196X]{John R. Weaver}
\altaffiliation{Brinson Prize Fellow}
\email{john.weaver.astro@gmail.com}
\affiliation{MIT Kavli Institute for Astrophysics and Space Research, 77 Massachusetts Ave., Cambridge, MA 02139, USA}

\author[0000-0002-8437-6659]{Can Xu}
\email{}
\affiliation{School of Astronomy and Space Science, Nanjing University, Nanjing, Jiangsu 210093, China}
\affiliation{Key Laboratory of Modern Astronomy and Astrophysics, Nanjing University, Ministry of Education, Nanjing 210093, China}
\affiliation{Kavli Institute for the Physics and Mathematics of the Universe (WPI), The University of Tokyo, Kashiwa, Chiba 277-8583, Japan}

\begin{abstract}
We trace galaxy evolution across the cosmic web by applying a Multi-scale
Morphology Filter to the Hessian matrix of the James Webb Space Telescope COSMOS-Web density maps, classifying galaxies into clusters, filaments,
and the field over $0.4<z<5.5$. The
redshift precision and mass completeness of COSMOS-Web push the environmental
classification of galaxies to higher redshifts than previously reached in this
field. Separating the effects of stellar
mass and environment on star-forming galaxies (SFGs), we identify a transition
in how environment sets the star-formation rate (SFR). At $0.4<z<0.8$, filaments and
clusters suppress SFR by $11\%$ and $15\%$, respectively, relative to field galaxies, while at higher redshift clusters enhance it, reaching $16\%$ at $1.2<z<1.8$. SFGs in clusters are more massive than those in the field, and this stellar mass excess is not primarily associated
with in-situ star formation, since galaxies with low specific SFR carry the larger mass excess over $0.8<z<3.5$. Quenching is dominated by environmental processes at
$z<1.2$ for low- and intermediate-mass galaxies. Filament preprocessing accounts for about half of the environmental quenching at $z\lesssim1.2$, decreasing to $30\%$ at the highest masses at $0.4<z<0.8$, where the cluster stage dominates. Within filaments at $z<1.2$, $30\%$ of that preprocessing at intermediate stellar mass takes place in
detected groups and the remainder in the extended filament
environment, with the group contribution negligible at the lowest and highest masses. Together, these results show that galaxy evolution is a multidimensional problem in which the large-scale environment is an important driver at different stages of cosmic history.
\end{abstract}


\section{Introduction} \label{sec:intro}
\setcounter{footnote}{0}

Galaxies form and evolve within large-scale structure (LSS) consisting of dense nodes, elongated filaments, flattened sheets, and voids, a pattern known as the cosmic web \citep{Bond1996}. These structures are formed through anisotropic gravitational collapse of the primordial density fluctuations \citep{Zeldovich1970} and are reproduced by cosmological simulations \citep{Springel2005}. The cosmic web was first traced with spectroscopic redshifts in the local Universe \citep{deLapparent1986, York2000, Colless2001}, and later with deep multiwavelength surveys such as COSMOS \citep{Scoville2007} and CANDELS \citep{Grogin2011, Koekemoer2011}, which made it possible to measure galaxy environments at earlier epochs \citep{Scoville2007LSS,Darvish2015,Taamoli2024,Chartab2020,Brinch2023,Hatamnia2026}.

The impact of the environment on galaxy properties is well established at low redshifts. Dense regions have higher fractions of massive galaxies, with a larger quiescent population than the field \citep{Kauffmann2004, Peng2010}. Environmental signatures have since been traced in star formation activity \citep{Scoville2013, Darvish2016, Chartab2020, Taamoli2024, Hatamnia2026}, morphology \citep{Capak2007, Bamford2009, Laishram2024, Laishram2026, Ghaffari2026}, and gas content and metallicity \citep{Tremonti2004,Sattari2021}. These effects strengthen toward lower redshift as environments mature and galaxies are subjected to their influence over longer timescales \citep{Peng2010, Chartab2020, Taamoli2025}.
The observed properties of galaxies are shaped by a combination of external mechanisms acting in dense environments, such as ram pressure stripping \citep{GunnGott1972}, environmental starvation or strangulation \citep{Peng2015}, and dynamical stirring through harassment and tidal interactions \citep{Moore1996}, and internal mechanisms that correlate with stellar mass, such as AGN feedback \citep{Fabian2012}, virial shock heating \citep{Keshet2017}, and morphological quenching \citep{Martig2009, Whitaker2026}.

Beyond $z \sim 1$ the picture is less settled. Some studies report that the local anticorrelation between star formation and density persists to high redshift \citep{Patel2009, Muzzin2012, Chartab2020}, others find no significant correlation or a weakening of the local trends \citep{Grutzbauch2011, Scoville2013, Darvish2016}, and several observe a reversal in which galaxies in denser environments are on average more star-forming \citep{Elbaz2007, Cooper2008, Lemaux2022, Taamoli2025}. These inconsistencies have been attributed to cosmic variance and selection effects, such as the growing photometric uncertainties and incompleteness of low-mass samples at high redshift, which also affect the environmental classification. The origin of these opposite trends therefore remains a long-standing open question. In this paper, we aim to address this question by testing how the stellar mass range of a sample affects the measured relation between star formation and environment.

% COSMOS-Web addresses these limitations. As the first wide-area JWST survey, it covers $0.54$~deg$^2$ of the COSMOS field with NIRCam imaging reaching $5\sigma$ depths of $27.2$ to $28.1$ AB mag, together with a parallel MIRI strip \citep{Casey2023, Shuntov2025}, and the resulting catalog is mass complete about $1$~dex deeper than COSMOS2020 with correspondingly improved photometric redshifts \citep{Shuntov2025}. In the first paper of this series, \citet{Hatamnia2026} reconstructed the projected density field of the COSMOS-Web, extending environmental measurements to $z \sim 7$, and established how stellar mass, star formation, and quenching correlate with the scalar overdensity across cosmic time.

The star-formation rate (SFR) of star-forming galaxies (SFGs) has been reported to increase toward denser regions \citep{Brinch2023, Taamoli2024, Hatamnia2026}. However, these measurements are affected by the dependence of SFR on stellar mass. Since SFGs in dense environments are typically more massive, their higher SFR in these structures may simply reflect their higher stellar mass rather than an environmental enhancement of star formation \citep{Noeske2007, Speagle2014}. It is not clear whether the observed SFR--environment trends are driven by the mass--environment relation. Therefore, measuring the SFR at fixed stellar mass is needed to disentangle the effects of environment and stellar mass \citep{Jego2026b}.

SFGs in dense environments are systematically more massive than their field counterparts, with this excess already established at early epochs \citep{Brinch2023,Hatamnia2026}. The additional mass could arise from ongoing in-situ star formation, mergers, which can contribute to stellar mass growth and also enhance star formation during interactions \citep{Bundy2009,Patton2013,Ellison2013}, or earlier star formation and accelerated assembly in cluster progenitors \citep{Casey2016,ArangoToro2026}. However, the mild SFR enhancement observed in dense environments \citep{Brinch2023,Taamoli2024,Hatamnia2026} is too small at $z<1$ to build the measured excess within the available cosmic time, while current SFR alone cannot distinguish earlier star formation from external growth. We therefore use sSFR to test whether the excess is carried by galaxies still growing efficiently or by systems whose stellar mass is already largely assembled.

Following \citet{Peng2010}, quiescent galaxies are formed through both mass and environmental quenching, with the latter becoming increasingly important for low-mass galaxies toward lower redshift \citep{Chartab2020, Taamoli2025, Hatamnia2026}. Most measurements, however, treat environment as a single low-density to high-density (field-to-cluster) contrast and therefore do not establish where along the cosmic web quenching occurs. Enhanced passive fractions and fixed-mass quenching signatures have been detected in filaments at $z\lesssim0.9$ \citep{Sarron2019, Salerno2019}, but their contribution to the total environmental effect and its evolution with mass and redshift remain uncertain. Here, we use preprocessing to refer to environmental quenching that is already
present before galaxies reach the cluster environment \citep{McGee2009, Lopes2024}. Moreover, because filaments host galaxy groups, the apparent preprocessing signal may partly reflect group quenching rather than the filament environment itself \citep{Sarron2019}. Combining the COSMOS-Web environment classification with the group catalog \citep{Toni2025GG} allows us to constrain these contributions.

Addressing these questions requires assigning galaxies to clusters, filaments, and the field rather than describing environment only through a scalar overdensity. The Multi-scale Morphology Filter (MMF) provides such a classification by identifying cluster- and filament-like structures from the curvature of the density field across multiple physical scales \citep{Aragon2007}. Uncertainties and sample incompleteness limit the accuracy and redshift range of density field maps and MMF classifications in photometric surveys \citep{Malavasi2016}. Previous studies in COSMOS reached $z=1.2$ with COSMOS2015 and $z=4$ with COSMOS2020 \citep{Darvish2017, Taamoli2026}. COSMOS-Web provides substantially deeper mass completeness, improved photometric redshifts, and, through its longer wavelengths, an extended redshift range \citep{Casey2023, Shuntov2025}. Therefore, the density fields of \citet{Hatamnia2026} extend environmental measurements to $z\sim7$. We apply the MMF to these 2D density fields to classify galaxies into cluster, filament, and field environments and use the resulting framework to study how star formation, stellar mass assembly, and quenching vary across the cosmic web through cosmic time.

The paper is organized as follows. In Section~\ref{sec:data}, we describe the COSMOS-Web catalog, the density fields, and the group catalog. In Section~\ref{sec:methods}, we present the cosmic web classification method. Section~\ref{sec:results} presents the results of the environment classification and of the galaxy evolution analysis. In Section~\ref{sec:discussion}, we discuss our findings and compare them with previous studies, and we summarize our conclusions in Section~\ref{sec:summary}.

Throughout we adopt a flat $\Lambda$CDM cosmology with
$H_{0}=70$~km~s$^{-1}$~Mpc$^{-1}$, $\Omega_{m,0}=0.3$, and
$\Omega_{\Lambda,0}=0.7$, with magnitudes in the AB system \citep{Oke1974} and a Chabrier IMF \citep{Chabrier2003}.

%=======================%=======================%=======================%=======================%=======================%=======================%=======================%=======================%=======================%=======================%=======================

\section{Data} \label{sec:data}

COSMOS-Web is a James Webb Space Telescope (JWST) Cycle~1 Treasury program covering the central $0.54$~deg$^2$ of the COSMOS field with NIRCam imaging in F115W, F150W, F277W, and F444W, together with a $\sim0.19$~deg$^2$ non-contiguous parallel MIRI/F770W observation \citep{Casey2023}. The NIRCam mosaic reaches $5\sigma$ point-source depths of $27.2$--$28.1$~AB~mag, while the MIRI imaging reaches $25.2$--$26.0$~AB~mag. The NIRCam data reduction is described by \citet{Franco2025} and the MIRI reduction by \citet{Harish2025}. The work described in this paper makes use of the large-scale structure catalog of \citet{Hatamnia2026}, which provides density maps in the COSMOS-Web field. Galaxy properties are taken from the COSMOS2025 photometric catalog \citep{Shuntov2025}, which provides the photometric redshifts, stellar masses, and star-formation rates used here and is also the parent catalog of the group catalog described below. The final galaxy sample and the selection cuts follow \citet{Hatamnia2026}, leading to a mass-selected sample of $\sim157{,}000$ galaxies over $0.4 < z < 7$. Galaxies are selected with F150W $<27.35$, $\sigma_z/(1+z)<0.1$, $\chi^2/N_{\rm filters}<3$, and $\log(M_\star/M_\odot)>8$, outside the HSC star masks, and the sample is mass complete down to $\log(M_\star/M_\odot)\sim8.5$ at $z\sim7$ \citep{Hatamnia2026}.

The density reconstruction of \citet{Hatamnia2026} divides the COSMOS-Web volume into $157$ redshift slices of fixed comoving width $\Delta\chi=35\,h^{-1}$~Mpc, spanning $0.4<z<9.5$. In each slice, galaxies are weighted by their photometric-redshift probability distributions and used to estimate the projected surface density $\sigma^{s}(\mathbf{X})$ with a weighted kernel-density estimator. The estimator uses a von Mises--Fisher kernel on the sky, with a slice-dependent global bandwidth selected by leave-one-out cross-validation and rescaled locally following \citet{Abramson1982, Chartab2020}. The Subaru Hyper Supreme-Cam (HSC) star-masked regions \citep{Coupon2018} are filled with a
uniform distribution of artificial sources at the mean slice density so
they do not register as spurious voids, and edge effects are
corrected with the in-field kernel-integral factor
$\eta(\mathbf{X})$ \citep{Taamoli2024}. The output of each slice is the projected
surface density on a regular angular grid together with the
dimensionless contrast
$\delta=(\sigma^{s}-\bar\sigma^{s})/\bar\sigma^{s}$, where $\bar{\sigma}^{s}$ is the mean surface density in the slice.

We also use the COSMOS-Web group catalog of \citet{Toni2025GG} to locate galaxy groups within
the cosmic web and to measure their contribution to the quenching that takes place in filaments,
as presented in Section~\ref{sec:groups}. The catalog was built by applying the Adaptive Matched Identifier
of Clustered Objects (AMICO; \citealt{Bellagamba2018, Maturi2019}) to the same
COSMOS-Web photometric catalog from \citet{Shuntov2025}. AMICO is a linear optimal matched filter that models the galaxy
distribution as an analytic group signal superimposed on a field-galaxy noise
component, and detects groups as peaks in the resulting amplitude map, using sky position, photometric redshift, and magnitude in the F150W reference
band. The catalog provides two data products. The first is a list of $1678$
candidate groups and protocluster cores over $0.08\leq z\leq3.7$, each with a
position, an AMICO redshift, a signal-to-noise ratio, an amplitude, and richness
estimates. The second is a membership list, which gives for each galaxy $i$ the probability $P_{ij}$ of belonging to each detected group $j$. Following the purity
calibration of \citet{Toni2025GG}, we select detections with
$S/N_{\rm nocl}>7$, the AMICO signal-to-noise ratio excluding the shot noise of group members, corresponding to a purity of $80\%$, which leaves $1343$
groups, and we use the membership probabilities of their member galaxies.

\section{Methods} \label{sec:methods}
We classify galaxies into cluster, filament, and field environments by
applying an MMF to the two-dimensional
density fields of \citet{Hatamnia2026}, following the general framework
introduced by \citet{Aragon2007} and applied to the COSMOS field by
\citet{Darvish2017} and \citet{Taamoli2026}. The MMF separates cluster- and filament-like
morphologies through the local curvature of the surface density field,
measured across a range of physical scales, and we then assign each
galaxy to a cluster, filament, or field environment.

For each redshift slice, we smooth the reconstructed density field by convolving it with a Gaussian kernel over logarithmically spaced physical scales from $0.4$ to $5.0$~Mpc \citep{Aragon2007}. Smaller scales fall below the resolution of the density maps and mainly respond to noise, while larger scales approach the lengths of filaments, merge neighboring structures, and make filaments isotropic and cluster-like \citep{Aragon2007}. At each smoothing scale, we compute the curvature of the smoothed density field by finding its Hessian matrix defined as follows:
\begin{equation}
H_{L}(\vec{r}) =
\begin{bmatrix}
\nabla^{2}_{xx}\sigma_{L}(\vec{r}) & \nabla^{2}_{xy}\sigma_{L}(\vec{r}) \\[0.4ex]
\nabla^{2}_{yx}\sigma_{L}(\vec{r}) & \nabla^{2}_{yy}\sigma_{L}(\vec{r})
\end{bmatrix},
\end{equation}
where $\vec{r}$ denotes angular coordinates on the sky, and $\sigma_{L}$ is the surface density smoothed at scale $L$,
\begin{equation}
\begin{aligned}
\sigma_{L}(\vec{r}) &= \left(\sigma^{s} \otimes G_{L}\right)(\vec{r}),\\
G_{L}(\vec{r}\,', \vec{r}) &= \frac{1}{2\pi L^{2}}
\exp\!\left(-\frac{|\vec{r}\,' - \vec{r}|^{2}}{2L^{2}}\right),
\end{aligned}
\end{equation}
and $G_{L}$ is a 2D Gaussian kernel.

The eigenvalues of the Hessian matrix, $\lambda_1$ and $\lambda_2$,
measure the local curvature of the density field along the two principal
directions. We order them such that $|\lambda_1|\leq|\lambda_2|$. At a local density peak the field curves downward in every
direction, so both eigenvalues are negative. A filament instead curves across its axis
and only weakly along it, so the eigenvalue perpendicular to the filament is negative and
larger in absolute value than the one along it. The sign of the curvature therefore 
defines a binary mask, $\epsilon_{\rm cluster} = 1$ where both eigenvalues are
negative ($\lambda_1 \leq 0$ and $\lambda_2 \leq 0$) and $\epsilon_{\rm filament}
= 1$ where $\lambda_2 \leq 0$, and zero otherwise. The two eigenvalues are comparable in magnitude
where the curvature is isotropic and very different where it is elongated. The relative amplitudes of the
eigenvalues therefore set how strongly the curvature resembles each morphology
through a resemblance ratio, $D_{\rm cluster} = |\lambda_1|/|\lambda_2|$ for
clusters and $D_{\rm filament} = 1 - |\lambda_1|/|\lambda_2|$ for filaments.
Both range from $0$ to $1$. $D_{\rm cluster}$ approaches unity for isotropic, cluster-like
curvature, while $D_{\rm filament}$ approaches unity for elongated, filamentary curvature. Following \citet{Frangi1998}, the
resemblance is passed through a filter that enhances the target
morphology while suppressing the other,
\begin{equation}
M_{\rm (cluster/filament)} =
\exp\!\left(-\frac{D_{\rm (filament/cluster)}}{2\beta^{2}}\right),
\end{equation}
where $\beta$ controls the aggressiveness of the filter, setting how sharply it falls off as the
curvature departs from the target shape, and we adopt
$\beta = 0.5$, the typical value that balances morphological selectivity against contamination from other morphologies \citep{Frangi1998, Aragon2007, Darvish2017}.
To suppress low-amplitude noise, we include a contrast term based on the overall
curvature strength \citep{Frangi1998},
\begin{equation}
I = 1 - \exp\!\left(-\frac{\mathrm{Norm}^{2}}{2c^{2}}\right),
\end{equation}
where $\mathrm{Norm} = \sqrt{\lambda_{1}^{2} + \lambda_{2}^{2}}$ measures the total strength of
the curvature and $c$ sets the level below which it is treated as noise, so that $I$ approaches
zero in flat regions and unity where the curvature is strong. We take $c = 0.5\,\max(\mathrm{Norm})$, with the maximum over all smoothing scales in each redshift
slice, so that the same relative cut is applied at every redshift.

The cluster and filament signal maps at a given scale, L, combine the morphology response and the contrast term, restricted by the sign of the curvature,
\begin{equation}
S_{L}^{\rm cluster/filament} =
\epsilon_{\rm cluster/filament}\,
M_{\rm cluster/filament}\,
I,
\end{equation}
and both maps are defined over the full field, so every position carries a
cluster and a filament signal. Because cosmic-web structures appear on a range of scales, the final
signal map in each redshift slice is built by taking, at every pixel, the
maximum signal across all smoothing scales, $S = \max(S_{L})$, which
makes the result independent of any single scale. We also keep the scale
at which this maximum is reached.

We then assign each galaxy a cluster and filament signal by bilinearly
interpolating the signal maps to its position in each slice. Since a
galaxy contributes to several slices through its photometric-redshift
probability distribution, its final signal is the weighted average over
those slices,
\begin{equation}
S_{\rm cluster/filament}(g) =
\sum_{i} w_{i}^{g}\,
S_{\rm cluster/filament}^{i}(\mathbf{x}_g)
,
\end{equation}
where $w_{i}^{g}$ is the weight of galaxy $g$ in slice $i$ and
$S_{\rm cluster/filament}^{i}(\mathbf{x}_g)$ is the interpolated signal at
its position in that slice.

To classify galaxies into environments using filament and cluster signal maps, we need to set a threshold on the signal. Both maps carry a value between zero and unity at every pixel, and we scan a range of candidate thresholds and keep as structures only the pixels lying above the adopted value. 
Several criteria can be used to set these thresholds, and we adopt one for each map (Figure~\ref{fig:signal_th_A}). For the cluster maps, we use the area fraction $A(<S)$, the fraction of the map area whose signal falls below $S$. 
It rises from zero to unity as the candidate threshold increases, and we adopt the threshold at the knee of this curve, where its second derivative is most negative \citep{Taamoli2026}. Beyond the knee the curve becomes flat, so raising the cut any further removes very little additional area.
The knee therefore marks the transition between the diffuse background and the compact high-signal structures. For the filament maps, we count the number of distinct connected structures above each candidate threshold.
This number rises up to a peak and then declines as structures fragment and the weaker ones disappear, and the peak is adopted as the filament threshold \citep{Aragon2007, Darvish2017, Taamoli2026}.

Other combinations of the two criteria give nearly identical classifications
and are examined in Appendix~\ref{app:thresholds}. We determine both thresholds in every slice and fit
each per-slice threshold array with a linear relation as a function of redshift,
$S^{\rm th}(z) = a\,z + b$, and we evaluate the fitted
relation at each galaxy's redshift. A galaxy is classified as a cluster
member where its cluster signal exceeds the cluster threshold and dominates
its filament signal. Galaxies that are not in clusters but whose filament
signal exceeds the filament threshold are classified as filament members,
and all remaining galaxies are assigned to the field.

\section{Results} \label{sec:results}

\subsection{Cosmic Web Classification} \label{sec:classification}

\begin{figure*}
    \centering
    \includegraphics[width=\textwidth,height=\textheight,keepaspectratio]{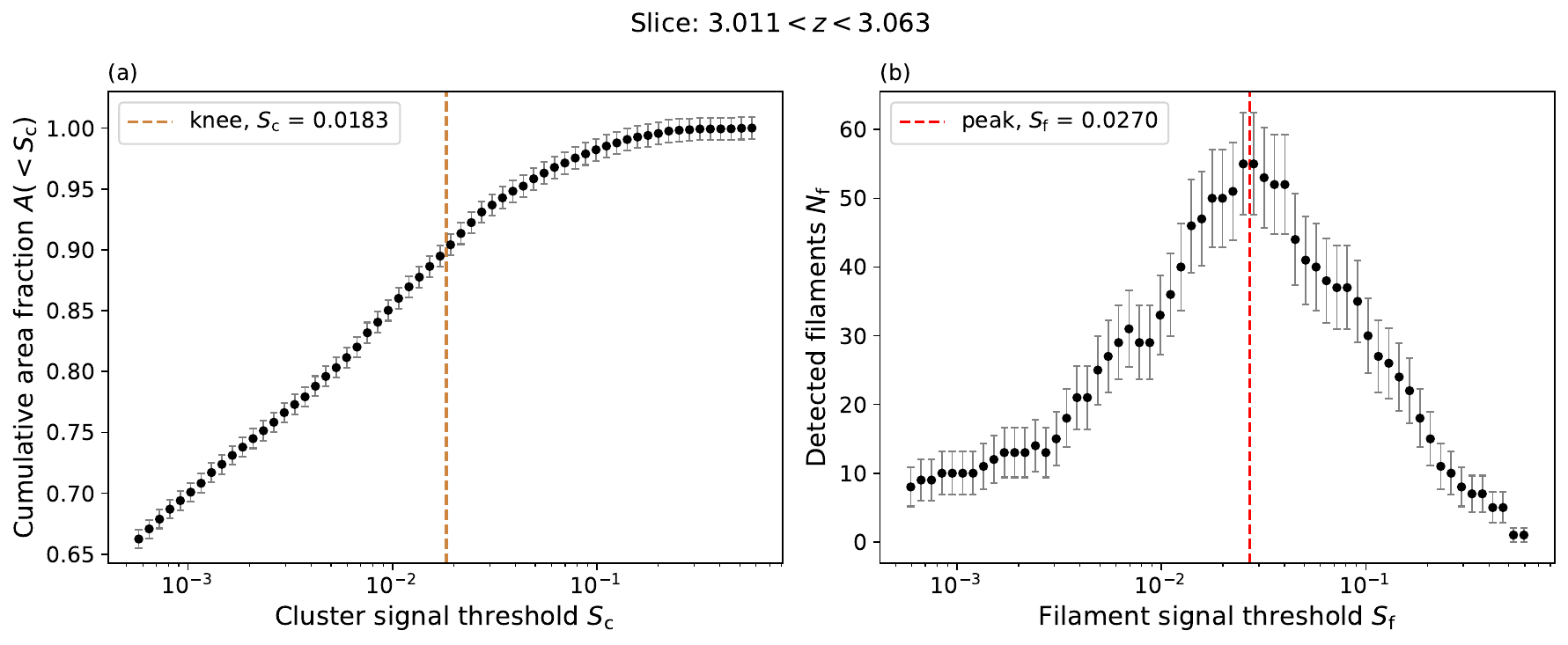}
\caption{The two threshold criteria applied to the cluster and filament signal
maps of a single redshift slice at $3.011<z<3.063$. Left, cumulative area fraction below a candidate cluster threshold, with the knee of the curve marked. Right, number of distinct
connected filamentary structures detected above a candidate filament threshold,
with the peak marked.}
    \label{fig:signal_th_A}
\end{figure*}

Figure~\ref{fig:signal_th_A} illustrates cluster and filament signal threshold criteria on a single slice at
$3.011<z<3.063$. The cumulative area fraction $A(<S_{\rm cluster})$ flattens toward
high signal, giving a knee at $S_{\rm cluster}=0.0183$, while the number of connected filamentary structures
peaks at $S_{\rm filament}=0.0270$. The threshold relations are
$S_{\rm cluster}^{\rm th}(z) = 7.68\times10^{-4}\,z + 1.11\times10^{-2}$
and $S_{\rm filament}^{\rm th}(z) = 6.19\times10^{-3}\,z + 2.27\times10^{-2}$.

\begin{figure*}
    \centering
\includegraphics[width=0.70\textwidth,height=0.7\textheight,keepaspectratio]{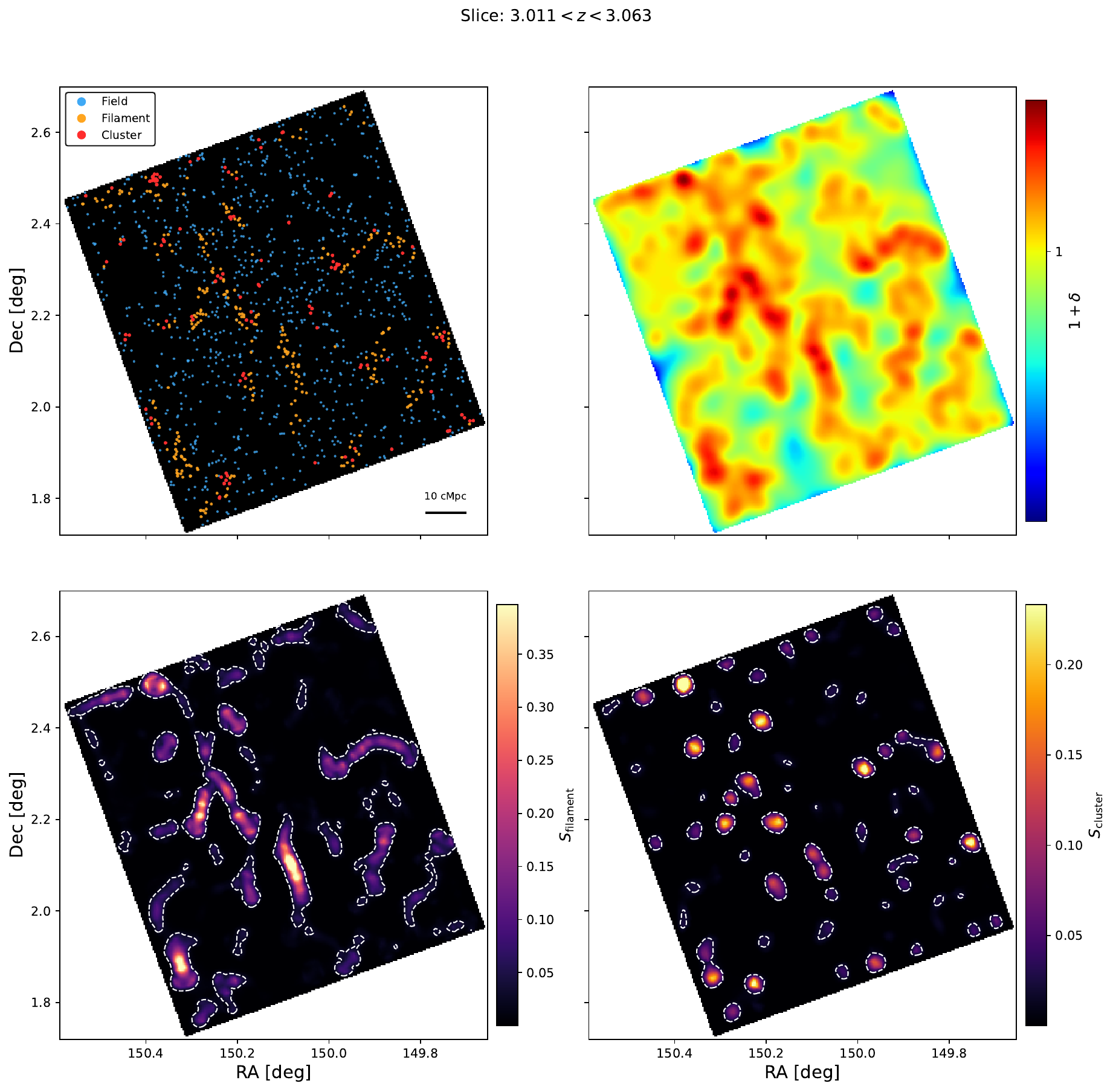}
\caption{A redshift slice at $3.011<z<3.063$ classified with the adopted thresholds. Top left,
galaxies colored by environment (red clusters, orange filaments, blue field); top right,
overdensity map $1+\delta$ from \citet{Hatamnia2026}; bottom left, filament signal
$S_{\rm filament}$; and bottom right, cluster signal $S_{\rm cluster}$, dashed contours showing
structures above the adopted thresholds. The bar in the top-left panel marks $10$~comoving Mpc.}
    \label{fig:slice_example}
\end{figure*}

Figure~\ref{fig:slice_example} illustrates the classification for a
slice at $3.011<z<3.063$. The top-left panel shows the galaxies in the slice colored by their assigned environment. The top-right panel shows the overdensity field from \citet{Hatamnia2026}. The bottom-left and bottom-right panels show the
filament and cluster signal maps with the structures above the
adopted thresholds shown by outlined contours.
The compact, high-curvature peaks of the density field are
classified as clusters, the elongated structures connecting them are classified as filaments,
and the remainder as field.

In total, at $0.4\leq z<5.5$, the adopted classification places $14{,}926$ galaxies ($9.5\%$) in clusters, $41{,}926$ ($26.6\%$) in filaments, and $100{,}549$ ($63.9\%$) in the field.
Because the signal maps are
normalized within each redshift slice, these classes trace the
most cluster-like and filament-like regions at each redshift
rather than virialized clusters. We find that the environment
fractions vary by less than $7$ percentage points across redshift bins around $64\%$ field, $27\%$ filament and $9\%$ cluster below $z=5.5$, and then move to $55\%$ field, $30\%$ filament and $15\%$ cluster over $5.5<z<7$.
Classifying a region as a filament or a
cluster depends on the ratio $|\lambda_1|/|\lambda_2|$ of the two
Hessian eigenvalues, that is, on the shape of the density field
rather than on the density contrast alone. At $5.5<z<7$ the sample
is much sparser, with $\sim550$ galaxies per slice compared with
$\sim3{,}000$ at $4<z<5.5$. The density maps of \citet{Hatamnia2026}
remain coherent to $z\sim7$ and still separate overdense from
underdense regions, but at these redshifts the sparse sampling
cannot trace the shape of the density field reliably. We therefore
attribute this shift to observational limits rather than to the
evolution of the cosmic web, and restrict the environment catalog
and all subsequent analysis to $z<5.5$.

\subsection{Galaxy Evolution Across the Cosmic Web}
\label{sec:galaxy_evolution}

\subsubsection{Star Formation at Fixed Stellar Mass Across Environments} \label{sec:sfr_ms}

The star-formation rate and quiescent fraction depend on stellar mass
and environment, and the two effects are degenerate, since
dense environments host more massive galaxies \citep{Baldry2006, Peng2010}. We select SFGs using the rest-frame NUV$rJ$ criterion of \citet{Ilbert2013}, namely $M_{\rm NUV}-M_r \leq 3.1$ or $M_{\rm NUV}-M_r \leq 3(M_r-M_J)+1$, and classify the remaining galaxies as quiescent.
We first isolate the environmental influence on star formation by comparing SFGs at fixed stellar mass within each redshift bin.
At each redshift interval, we fit a linear relation between the SFR and stellar mass of all SFGs in our sample,
\begin{equation}
\label{eq:SFRMS}
\log \mathrm{SFR}_{\mathrm{fit}}(M_\star)
=
\alpha_{\rm MS} \log M_\star + \beta_{\rm MS} ,
\end{equation}
where $\alpha_{\rm MS}$ and $\beta_{\rm MS}$ are determined independently in each redshift bin. For each galaxy $g$, we then measure its SFR offset from the fitted relation at the same stellar mass as
\begin{equation}
\Delta \log \mathrm{SFR}_g
=
\log \mathrm{SFR}_g
-
\log \mathrm{SFR}_{\mathrm{fit}}(M_{\star,g}) .
\end{equation}
Positive and negative values of $\Delta \log \mathrm{SFR}$ therefore indicate SFRs above and below those of SFGs with the same stellar mass and similar redshift, respectively.

\begin{figure}
    \centering
    \includegraphics[width=1\linewidth]{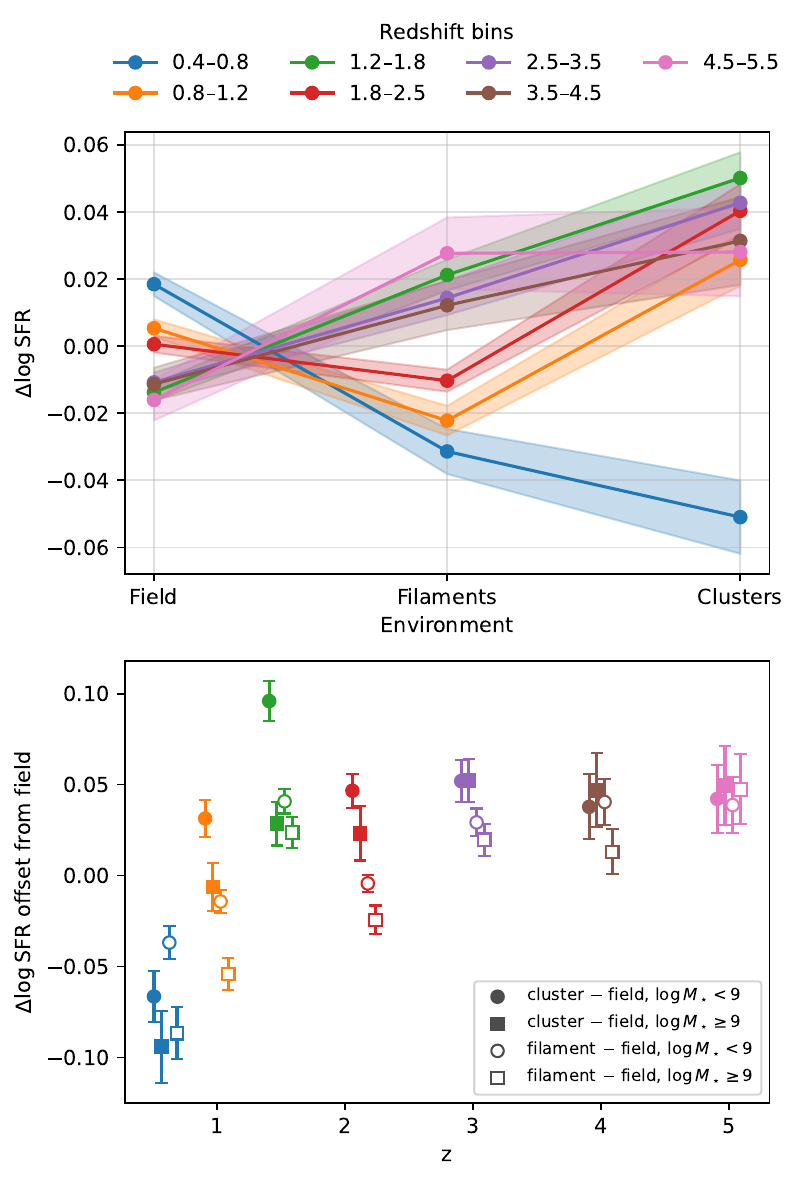}
    \caption{Top, mean $\Delta \log \mathrm{SFR}$
    of SFGs versus environment
    (field, filament, cluster) in bins of
    redshift. The SFR of each galaxy is
    compared with the fitted SFR--stellar mass
    relation at the same stellar mass
    and within the same redshift bin. SFGs in
    denser environments have SFRs
    suppressed by $\sim11$--$15\%$ at the lowest redshift and enhanced 
    by up to $\sim16\%$ in clusters at higher redshifts.
    Bottom, difference in mean
    $\Delta \log \mathrm{SFR}$ between cluster/filament SFGs and
    field SFGs, for $\log M_\star<9$
    and $\log M_\star\geq9$. Colors match the redshift
    bins in the top panel.}
    \label{fig:dsfr_env}
\end{figure}

Figure~\ref{fig:dsfr_env} (top) shows the
mean $\Delta \log \mathrm{SFR}$ of SFGs as
a function of environment in each redshift
bin. After accounting for the dependence of
SFR on stellar mass within each redshift
bin, the SFR of SFGs shows a clear
dependence on environment, with the sign of
the trend changing with redshift.
In the lowest-redshift bin ($0.4<z<0.8$),
SFGs in filaments and clusters lie
below the field, and are suppressed by
$11\pm2\%$ and $15\pm2\%$,
respectively. Above $z\sim0.8$ the
trend reverses and SFGs in clusters lie above the field, 
with the
cluster offset growing from $5\pm2\%$ at $0.8<z<1.2$ to
$16\pm2\%$ at $1.2<z<1.8$.
The cluster SFR enhancement relative to the
field reaches $12\pm2\%$ at
$2.5<z<4.5$ before declining to
$11\pm4\%$ at
$4.5<z<5.5$. The filament
offset is smaller or equal compared to the cluster offset
in every bin, consistent
with their role as transitional regions
where galaxies are only partially
processed before reaching clusters.

The bottom panel of
Figure~\ref{fig:dsfr_env} shows the same
offsets from the field for SFGs below and
above $\log M_\star=9$. At $0.4<z<0.8$
cluster SFGs in both mass ranges are
suppressed, by $14\pm3\%$ and $20\pm4\%$, so the
low-redshift suppression does not depend
on stellar mass. At $0.8<z<2.5$ the
cluster enhancement comes mainly from SFGs
with $\log M_\star<9$, which lie
$8$--$25\%$ above the field, while the offset for $\log M_\star\geq9$ is smaller, between $-1\%$ and $7\%$.
At $2.5<z<3.5$ both mass ranges are
enhanced by a similar amount, $13\pm3\%$ for both.
In filaments, SFGs with $\log M_\star\geq9$ are more suppressed than those below the split, by $18\pm3\%$ against $8\pm2\%$ at $0.4<z<0.8$, and by $12\pm2\%$ against $3\pm1\%$ at $0.8<z<1.2$. Using the median instead of the
mean gives offsets of the same sign and
similar size.

Allowing for curvature in the
SFR--stellar mass relation (Equation~\ref{eq:SFRMS}), using a
quadratic or broken power-law fit,
changes the environmental offsets in
$\Delta\log{\rm SFR}$ by less than
0.005\,dex in every redshift bin. This is small compared to the
offsets themselves (0.01 to
0.07\,dex), so our results do not
depend on the choice of fit. Moreover, changing the mass split from $\log M_\star=9$ gives the same result,
with SFGs below the split carrying most
of the cluster enhancement at
$0.8<z<2.5$.

\subsubsection{The Origin of the Stellar Mass Excess of Cluster Star-Forming Galaxies}

Star-forming galaxies in clusters have higher stellar mass on average than those in
the field, and we examine what drives that excess. There are three scenarios for the observed increase in the stellar mass of
galaxies in clusters with respect to the field. Galaxies can build mass in
situ by forming stars efficiently from their own gas, gain mass externally
through mergers, or have built mass through earlier star formation that has already
consumed much of their gas. We use the sSFR to separate
these possibilities, since it records how actively a galaxy is still forming
stars relative to the mass it has already assembled.

In each redshift bin we take the
SFGs below the $20$th and
above the $80$th percentile of $\mathrm{sSFR}$. The high-$\mathrm{sSFR}$
sample consists of galaxies that are still forming stars rapidly for their
mass, so it tests whether ongoing, efficient star formation is able to
produce the cluster mass excess. The low-$\mathrm{sSFR}$ group consists of galaxies with low current star
formation relative to their stellar mass, which is the
signature expected if the mass was assembled by mergers or by a past burst
that has since faded, so it tests the external and prior-growth channels. It is worth noting that changing the percentile cuts of low- and high-$\mathrm{sSFR}$ does not change the results.

\begin{figure}
    \centering
    \includegraphics[width=1\linewidth]{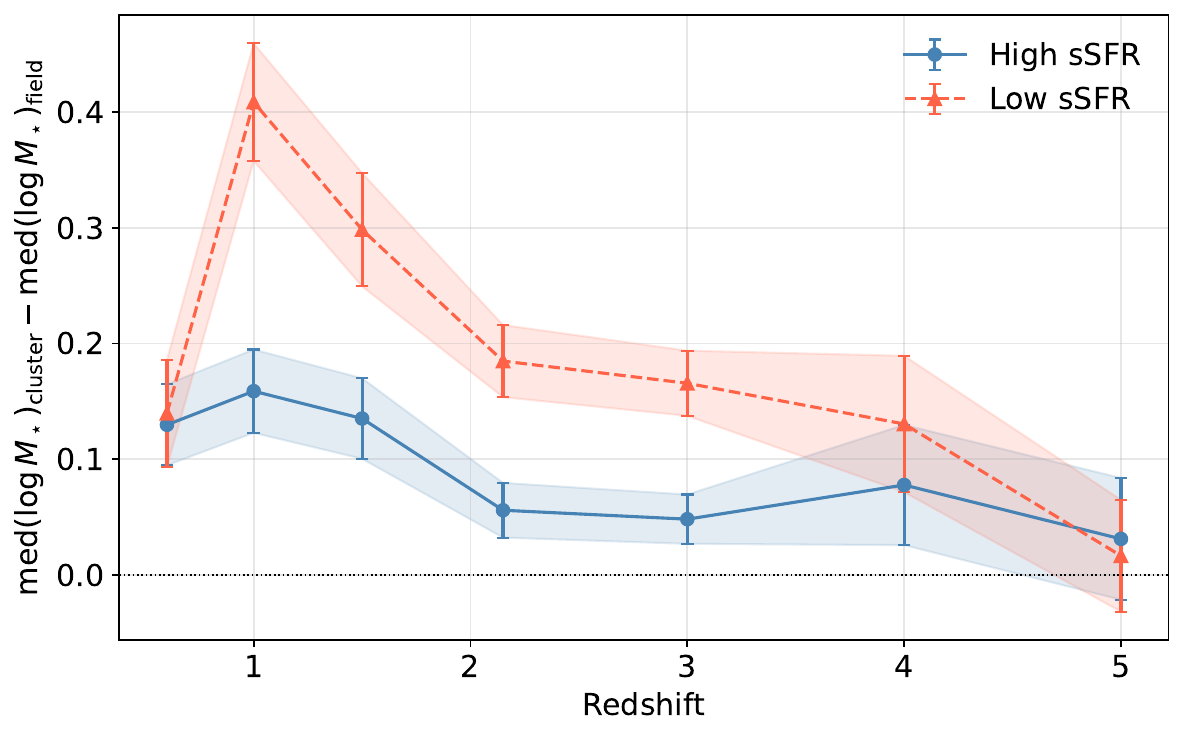}
    \caption{Median stellar mass difference between cluster and field
    SFGs,
    versus redshift, for the high-$\mathrm{sSFR}$ and low-$\mathrm{sSFR}$
    groups defined by the $20$th and $80$th percentiles of $\mathrm{sSFR}$ in
    each redshift bin. Shaded bands show bootstrap uncertainties. The
    low-$\mathrm{sSFR}$ group shows the larger mass offset from $z\simeq0.8$ to
    $z\simeq3.5$, indicating that the mass excess is dominated by high-mass,
    low-$\mathrm{sSFR}$ SFGs.}
    \label{fig:mass_excess_ssfr}
\end{figure}

Figure~\ref{fig:mass_excess_ssfr} shows the median stellar mass difference
between cluster and field SFGs,
$\operatorname{med}(\log M_\star)_{\rm cluster}
-\operatorname{med}(\log M_\star)_{\rm field}$,
as a function of redshift for the two groups, with bootstrap uncertainties.
Both groups show a positive offset at all redshifts, confirming that cluster
SFGs are more massive than their field counterparts. From
$z\simeq0.8$ to $z\simeq3.5$ the low-$\mathrm{sSFR}$ group carries the larger
offset, higher than the high-$\mathrm{sSFR}$ group by $0.12$ to $0.25$~dex, and at
the highest redshifts the two groups converge within their uncertainties. The
mass excess is therefore associated mainly with the high-mass, low-$\mathrm{sSFR}$
galaxies rather than with the actively star-forming ones. We interpret this as favoring mass growth through mergers or
through earlier bursts over efficient in-situ star formation as the origin of
the cluster mass excess over this redshift range.

We note that a low sSFR does not uniquely identify
mergers. A galaxy can also reach high mass and low $\mathrm{sSFR}$ through a
recent starburst that raised its mass while depleting its gas. Both a merger history and a faded
burst produce the same high-mass, low-$\mathrm{sSFR}$ signature in this
measurement, so the present data can show that the excess is tied to that
population without separating the two mechanisms. Distinguishing them requires
information about the morphologies and the star-formation
histories of the galaxies, which would reveal merger remnants through
structural disturbance and faded bursts through their mass-weighted ages. We
leave this to future work.

\subsubsection{Mass Quenching, Environmental Quenching, and Filament Preprocessing}

The effects of environment and stellar mass on galaxy quenching have been
studied previously by \citet{Baldry2006, Peng2010, Chartab2020}. In this framework, the quiescent population is produced by
both internal processes that correlate with stellar mass and external
processes that depend on the environment. However, galaxies do not move from
the field to clusters in a single step. They are also found in filaments and
group-like structures before they reach the cluster environment, so part of
the environmental effect may already be in place before they reach clusters
\citep{Sarron2019, Salerno2019, Ando2026}. We therefore quantify the mass-related and total environmental quenching
efficiencies separately, and then decompose the total environmental effect into
the preprocessing contribution in filaments and the remaining cluster-stage
contribution.

Following \citet{Peng2010}, we define the mass quenching efficiency
using field galaxies as the reference environment. Here, $f_{\rm SF}(M_\star,z)$ is the fraction of galaxies that are star forming in a given stellar mass and redshift bin. In each redshift bin, the
lowest stellar mass bin, $M_{\star,0}$, is used as the reference
mass bin to measure the reduction in the star-forming fraction toward higher stellar mass. The mass quenching efficiency is

\begin{equation}
\epsilon_{\rm mass}(M_\star,z)
=
1 -
\frac{
f_{\rm SF,field}(M_\star,z)
}{
f_{\rm SF,field}(M_{\star,0},z)
}.
\end{equation}

This gives the increase in the quenched population with stellar mass in the
field, where the environmental contribution is minimized. It therefore
measures the mass-related part of quenching rather than the effect of
filaments or clusters.

The total environmental quenching efficiency is measured at fixed stellar
mass by comparing clusters to the field,

\begin{equation}
\epsilon_{\rm field\rightarrow cluster}(M_\star,z)
=
1 -
\frac{
f_{\rm SF,cluster}(M_\star,z)
}{
f_{\rm SF,field}(M_\star,z)
}.
\end{equation}

We refer to this in the text as the total environmental quenching
efficiency, which was defined by \citet{Peng2010} and used in other studies \citep{Chartab2020,Taamoli2025,Hatamnia2026}. It measures the total
environmental deficit of SFGs in clusters relative to the
field at the same stellar mass and redshift.

To compare the strength of mass and environmental quenching, we define the
normalized difference

\begin{equation}
\Delta_{\epsilon}(M_\star,z)
=
\frac{
\epsilon_{\rm field\rightarrow cluster}(M_\star,z) -
\epsilon_{\rm mass}(M_\star,z)
}{
\epsilon_{\rm field\rightarrow cluster}(M_\star,z) +
\epsilon_{\rm mass}(M_\star,z)
}.
\end{equation}

Positive values of $\Delta_{\epsilon}$ mean that environmental quenching is
stronger than mass quenching, while negative values mean that mass quenching
is stronger. Values close to zero indicate that the two effects are
comparable. Since this ratio becomes unstable when both efficiencies are
close to zero, we only use it where
$|\epsilon_{\rm field\rightarrow cluster}
+\epsilon_{\rm mass}|>0.05$ and both
efficiencies have $|\epsilon|/\sigma\geq0.2$.

To identify where the environmental effect appears along the cosmic web, we
split the total field-to-cluster efficiency into a field-to-filament term
and a filament-to-cluster term. The preprocessing efficiency is

\begin{equation}
\epsilon_{\rm field\rightarrow filament}(M_\star,z)
=
1 -
\frac{
f_{\rm SF,filament}(M_\star,z)
}{
f_{\rm SF,field}(M_\star,z)
}.
\end{equation}

This measures the reduction in the star-forming fraction from the field to
filaments. A positive value means that galaxies in filaments are already
more quenched than field galaxies at the same stellar mass and redshift,
which is the signature of preprocessing.

The remaining cluster-stage efficiency is

\begin{equation}
\epsilon_{\rm filament\rightarrow cluster}(M_\star,z)
=
1 -
\frac{
f_{\rm SF,cluster}(M_\star,z)
}{
f_{\rm SF,filament}(M_\star,z)
}.
\end{equation}

This measures the additional reduction in the star-forming fraction between
filaments and clusters. It is therefore the part that happens after the filament stage. By
construction the two components combine to give the total field-to-cluster effect
through
$1-\epsilon_{\rm field\rightarrow cluster}=
(1-\epsilon_{\rm field\rightarrow filament})
(1-\epsilon_{\rm filament\rightarrow cluster})$.

The total field-to-cluster change in the star-forming fraction can be decomposed into a field-to-filament contribution and a subsequent filament-to-cluster contribution. In logarithmic form, these contributions can be written as:

\begin{align}
\ln\left[\frac{f_{\rm SF,field}(M_\star,z)}
{f_{\rm SF,cluster}(M_\star,z)}\right]
&=
\ln\left[\frac{f_{\rm SF,field}(M_\star,z)}
{f_{\rm SF,filament}(M_\star,z)}\right]
\nonumber\\
&\quad+
\ln\left[\frac{f_{\rm SF,filament}(M_\star,z)}
{f_{\rm SF,cluster}(M_\star,z)}\right].
\end{align}

The first term represents the environmental effect already present in filaments, while the second represents the additional effect associated with the cluster stage. We therefore define the preprocessing share as:

\begin{equation}
f_{\rm preprocessing}(M_\star,z) =
\frac{\ln\left[\dfrac{
f_{\rm SF,field}(M_\star,z)}{
f_{\rm SF,filament}(M_\star,z)}\right]}
{\ln\left[\dfrac{
f_{\rm SF,field}(M_\star,z)}{
f_{\rm SF,cluster}(M_\star,z)}\right]} .
\end{equation}

Values near unity mean that most of
the environmental quenching is already in place before galaxies reach
clusters, while values near zero mean that most of the environmental effect
appears only after galaxies enter the cluster environment. We do not
interpret this quantity when the total field-to-cluster difference is too
small, $|\ln(f_{\rm SF,field}/f_{\rm SF,cluster})|<0.02$, since the denominator becomes unstable. Above $z=1.2$ only the most massive bin passes this cut, so we show $f_{\rm preprocessing}$ for $0.4<z<0.8$ and $0.8<z<1.2$ only.

\begin{figure*}
    \centering
    \includegraphics[width=\textwidth]{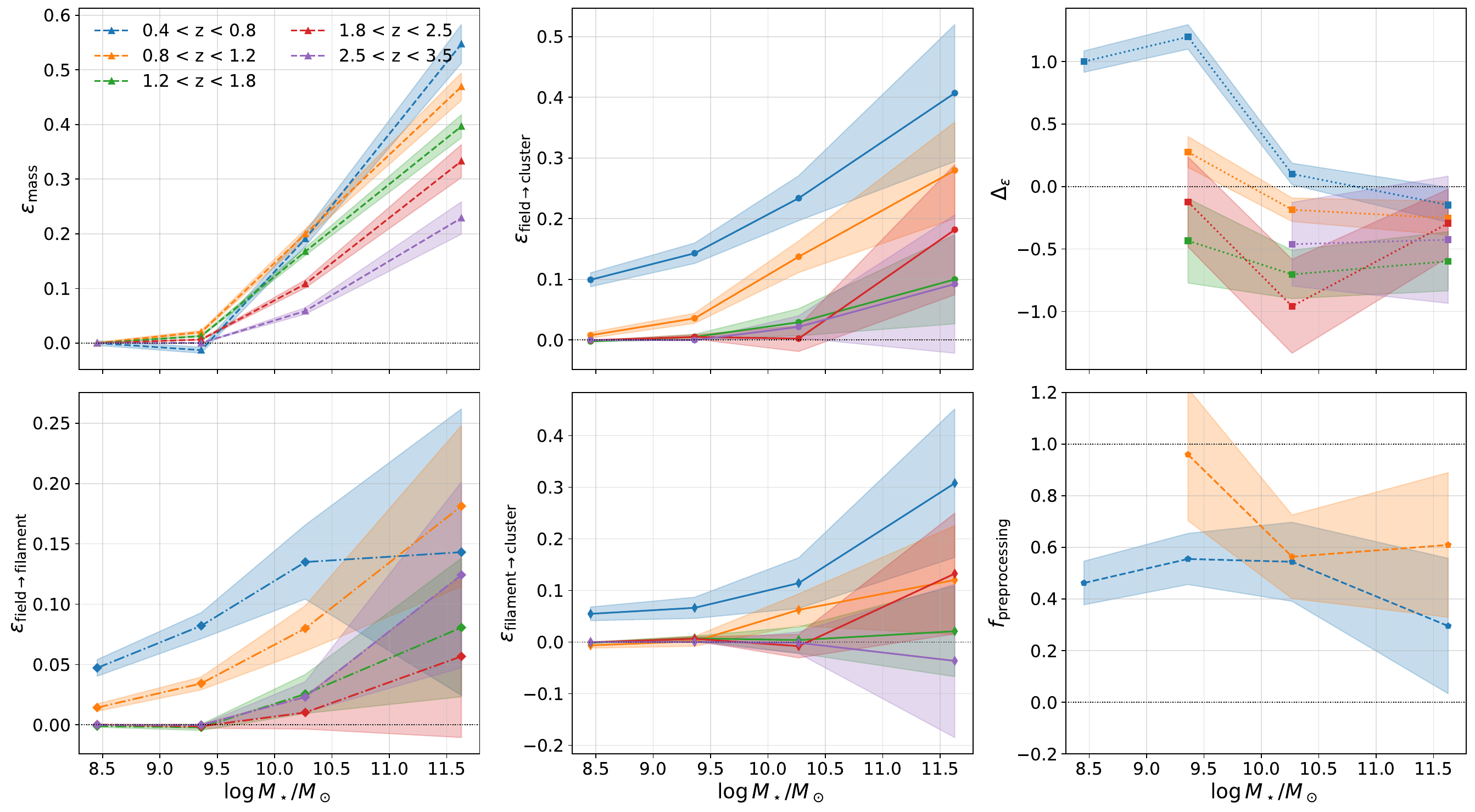}
    \caption{Quenching efficiencies as a function of stellar mass in
    different redshift bins. Top left: mass quenching efficiency,
    $\epsilon_{\rm mass}$, measured in the field relative to the lowest
    stellar mass reference bin. Top middle: total environmental quenching
    efficiency, $\epsilon_{\rm field\rightarrow cluster}$, measured from the
    field to clusters at fixed stellar mass. Top right: normalized
    difference between environmental and mass quenching,
    $\Delta_{\epsilon}=(\epsilon_{\rm field\rightarrow cluster}-
    \epsilon_{\rm mass})/(\epsilon_{\rm field\rightarrow cluster}+
    \epsilon_{\rm mass})$. In the lowest-mass reference bin $\epsilon_{\rm mass}=0$ by construction, so $\Delta_{\epsilon}=1$ there, and this point is shown only for $0.4<z<0.8$, where $\epsilon_{\rm field\rightarrow cluster}$ is nonzero at that mass. Bottom left: preprocessing efficiency,
    $\epsilon_{\rm field\rightarrow filament}$, measured from the field to
    filaments. Bottom middle: cluster-stage efficiency,
    $\epsilon_{\rm filament\rightarrow cluster}$, measured from filaments to
    clusters. Bottom right: preprocessing share, $f_{\rm preprocessing}$,
    which gives the fraction of the total field-to-cluster environmental
    effect already present in filaments. Different colors show redshift bins. Shaded regions show
    the propagated binomial uncertainties.}
    \label{fig:quenching_preprocessing}
\end{figure*}

The six quantities are shown in
Figure~\ref{fig:quenching_preprocessing}. The top row shows
$\epsilon_{\rm mass}$, $\epsilon_{\rm field\rightarrow cluster}$, and
$\Delta_{\epsilon}$, which compare mass quenching with the total
field-to-cluster environmental effect. The bottom row shows
$\epsilon_{\rm field\rightarrow filament}$,
$\epsilon_{\rm filament\rightarrow cluster}$, and
$f_{\rm preprocessing}$, which split the total environmental effect into the
filament preprocessing and cluster-stage components.

Across all redshift bins $\epsilon_{\rm mass}$ is zero at low
mass and rises steeply above $\log M_\star/M_\odot\simeq10$, reaching $0.55$ in the most massive bin at $0.4<z<0.8$ and declining
gradually with redshift to $0.23$ at $2.5<z<3.5$. The total environmental efficiency
$\epsilon_{\rm field\rightarrow cluster}$, however, is nonzero at low mass at $0.4<z<0.8$. It is $\approx0.10$ at $\log M_\star/M_\odot\simeq8.5$, and increases to $0.41$ at the
high-mass end. Its amplitude drops with redshift and at early times the
environmental effect is confined to the most massive galaxies. This is the
expected picture in which environmental quenching becomes more
effective toward low redshift as the cosmic web matures.

The normalized difference $\Delta_{\epsilon}(M_\star,z)$ shows how the relative
importance of environmental and mass quenching changes with stellar mass and redshift. In the lowest-redshift bin $0.4<z<0.8$, $\Delta_{\epsilon}$ stays positive up to $\log M_\star/M_\odot\simeq10$, meaning environmental quenching
dominates for low-mass galaxies, and then the sign changes by
$\log M_\star/M_\odot\simeq11.5$ as the mass quenching efficiency becomes more effective in the highest-mass bin.
In $0.8<z<1.2$ the low-mass value is
positive, while the high-mass values are negative. In $1.2<z<1.8$, the $\Delta_{\epsilon}$ values for high-mass galaxies are
negative at more than $2\sigma$,
reaching about $-0.70$ at $\log M_\star/M_\odot\simeq10$ and $-0.60$ at
$\simeq11.6$, indicating that mass quenching is the stronger channel at high
mass in this bin. The uncertainty on $\Delta_{\epsilon}$ is dominated by $\epsilon_{\rm field\rightarrow cluster}$ at $z>1.8$ because of the small sample of massive quiescent galaxies in clusters (clusters comprise only $9.5\%$ of the full sample). The mass efficiency remains well
constrained because it is measured from the large number of field galaxies. The overall pattern is a transition from mass-dominated quenching at high
mass at the earlier epochs $z>1.2$ toward environment-dominated
quenching at lower redshift $z<1.2$, where the environment dominates for
low-mass galaxies.

Splitting the total environmental effect into its two components shows that at low redshift a
substantial part of the environmental quenching is already achieved in
filaments. In the $0.4<z<0.8$ bin the field-to-filament efficiency
$\epsilon_{\rm field\rightarrow filament}$ is positive, and increases from about $0.05$ at $\log M_\star/M_\odot\simeq8.4$ to $0.14$ at the high-mass end, while the filament-to-cluster efficiency $\epsilon_{\rm filament\rightarrow cluster}$ is $0.06$ at low mass and rises to $0.11$ at $\log M_\star/M_\odot\simeq10$ at $2\sigma$ and a larger but less certain $0.31$ in the most massive bin.
In the $0.8<z<1.2$ bin the field-to-filament efficiency $\epsilon_{\rm field\rightarrow filament}$ is weaker but still positive at intermediate mass and reaches $0.18$ at the high-mass end, while the filament-to-cluster efficiency $\epsilon_{\rm filament\rightarrow cluster}$ is consistent with zero below $\log M_\star/M_\odot\simeq10$ and reaches $0.12$ in the most massive bin.
Above $z\simeq1.2$ the field-to-filament efficiency
$\epsilon_{\rm field\rightarrow filament}$ is consistent with zero at all
masses, and the filament-to-cluster efficiency
$\epsilon_{\rm filament\rightarrow cluster}$ is also consistent with zero. Therefore, at higher redshifts neither stage shows a significant environmental effect, and the filament contribution is mostly present at low redshifts in our data.

The preprocessing share $f_{\rm preprocessing}$ quantifies this split. In the $0.4<z<0.8$ bin it is $0.46$ to $0.56$ up to $\log M_\star/M_\odot\simeq10.1$ and drops to $0.30\pm0.26$ in the most massive bin, where the cluster stage dominates.
In the $0.8<z<1.2$ bin the preprocessing share is higher at every mass, $0.96\pm0.26$ at $\simeq9.3$, decreasing to $0.56$ to $0.61$ at higher mass.
Therefore, filaments account for roughly half of the total environmental quenching, $58\pm7\%$ at intermediate mass and $53\pm5\%$ averaged over mass, with the share decreasing toward the highest masses and larger at $0.8<z<1.2$.
At higher redshifts the preprocessing share is not well constrained since the field-to-filament efficiency $\epsilon_{\rm field\rightarrow filament}$ is too small to be measured reliably.

\subsubsection{Group Contribution to Filament Preprocessing} \label{sec:groups}
The filament preprocessing measured above raises the question of where
inside filaments the star-forming fraction is reduced. Filaments host
groups of galaxies, and if the reduction is concentrated in those galaxies
then preprocessing is a group effect that happens to be located in
filaments rather than an effect of the filament environment itself.
We use the AMICO catalog of \citet{Toni2025GG}\footnote{The AMICO group catalog is built on COSMOS2025 DR1.0, while our sample uses DR1.1. Repeating the group analysis with DR1.0 gives results consistent with those presented here.} to measure the fraction of
the filament preprocessing that takes place in groups located in
filaments. We first assign each of the $1343$ AMICO detections with
$S/N_{\rm nocl}>7$ to a cosmic web environment using its members.
For a detection $j$ we sum the membership probabilities $P_{ij}$ of its
member galaxies separately over the field, filament, and cluster
galaxies, and we call $j$ a filament group when the filament weight is
the largest of the three and is at least half of the total weight of the
detection. This assigns $293$ of the $1343$ group detections to filaments.
For every galaxy $i$ we then define the probability that it belongs to a
filament group,
$p_{{\rm g},i} =\min\!\left(\sum_{j \in \rm filament\ groups} P_{ij},\; 1\right)$,
and, for the systematic check below, the analogous probability $p_{{\rm any},i}$
of belonging to any of the $1343$ detections regardless of its assigned
environment. Galaxies absent from the membership list are given $p=0$. The
filament galaxies have a mean $p_{\rm g}=0.18$ and a mean $p_{\rm any}=0.34$.

Rather than splitting filaments into group and non-group samples with a
hard cut on $p_{\rm g}$, which would discard the probabilistic
information in the membership catalog, we use $1-p_{\rm g}$ as a weight.
In each stellar mass and redshift cell we measure the star-forming
fraction that the filament population would have if its group members
were removed,
\begin{equation}
f_{\rm SF}^{\rm filament,ng}(M_\star,z)
=
1 -
\frac{
\sum_{i} \left(1-p_{{\rm g},i}\right) q_{i}
}{
\sum_{i} \left(1-p_{{\rm g},i}\right)
},
\end{equation}
where $q_{i}=1$ for a quiescent galaxy and $0$ for a star-forming one, and the sum runs over the filament galaxies of each stellar mass and redshift bin.

The total filament preprocessing in a cell can then be separated into a
part associated with the filament environment outside the detected
groups and a part associated with group membership,
\begin{align}
\ln\left[\frac{f_{\rm SF}^{\rm field}(M_\star,z)}
{f_{\rm SF}^{\rm filament}(M_\star,z)}\right]
&=
\ln\left[\frac{f_{\rm SF}^{\rm field}(M_\star,z)}
{f_{\rm SF}^{\rm filament,ng}(M_\star,z)}\right]
\nonumber\\
&\quad+
\ln\left[\frac{f_{\rm SF}^{\rm filament,ng}(M_\star,z)}
{f_{\rm SF}^{\rm filament}(M_\star,z)}\right].
\end{align}
We define the group share of the filament preprocessing as the second
term divided by the total,
\begin{align}
\label{eq:Fgroup}
F_{\rm group}(M_\star,z)
&=
\frac{\ln\left[\dfrac{
f_{\rm SF}^{\rm filament,ng}(M_\star,z)}{
f_{\rm SF}^{\rm filament}(M_\star,z)}\right]}
{\ln\left[\dfrac{
f_{\rm SF}^{\rm field}(M_\star,z)}{
f_{\rm SF}^{\rm filament}(M_\star,z)}\right]} ,
\end{align}
so that $F_{\rm group}$ approaches unity when the whole reduction in the
star-forming fraction between the field and filaments is carried by
group members, and approaches zero when it is carried by filament
galaxies outside the detected groups. Because group membership is
probabilistic and groups below the detection threshold are not
removed, some group members remain in the non-group sample, so
$F_{\rm group}$ is a lower limit. Combining it with the
preprocessing share gives the group share of the total field-to-cluster
environmental effect,

\begin{align}
F_{\rm total}(M_\star,z)
&=
\frac{\ln\left[\dfrac{
f_{\rm SF}^{\rm filament,ng}(M_\star,z)}{
f_{\rm SF}^{\rm filament}(M_\star,z)}\right]}
{\ln\left[\dfrac{
f_{\rm SF}^{\rm field}(M_\star,z)}{
f_{\rm SF}^{\rm cluster}(M_\star,z)}\right]}
\nonumber\\
&=
f_{\rm preprocessing}(M_\star,z)\,
F_{\rm group}(M_\star,z).
\end{align}

\begin{figure}
    \centering
    \includegraphics[width=1\linewidth]{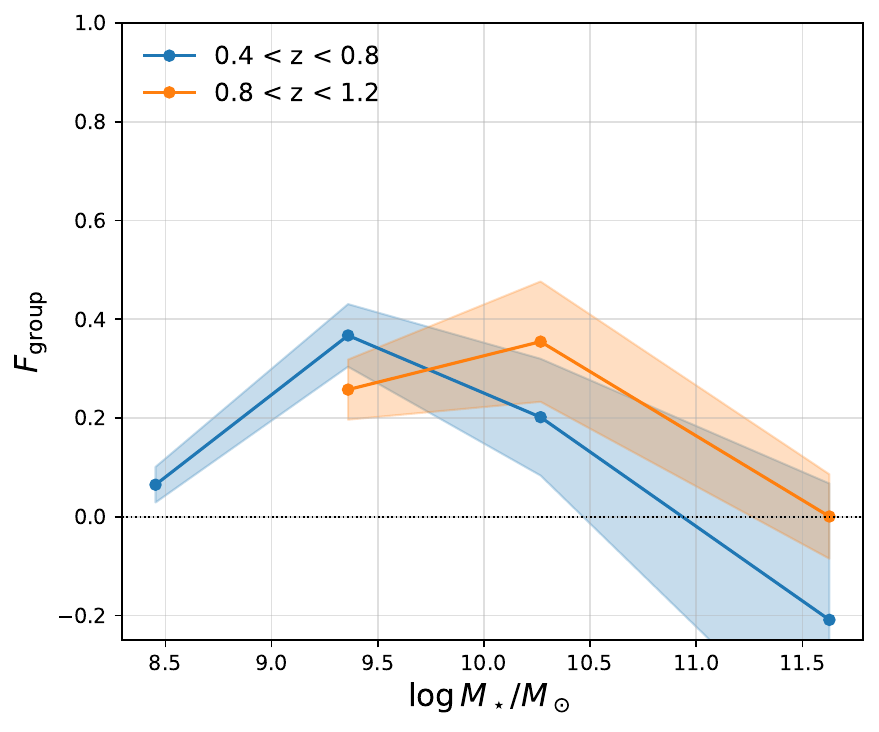}
    \caption{Group share of the filament preprocessing, $F_{\rm group}$, as a function of
stellar mass, for $0.4<z<0.8$ and $0.8<z<1.2$. Shaded regions show bootstrap
uncertainties. $F_{\rm group}$ peaks at intermediate stellar mass in both
redshift bins, where roughly $20$ to $37\%$ of the filament preprocessing is
associated with AMICO group membership.}
    \label{fig:group_preprocessing}
\end{figure}

The group share of the filament preprocessing is shown in
Figure~\ref{fig:group_preprocessing}. $F_{\rm group}$ is largest at intermediate
stellar mass in both redshift bins, ranging from $0.20$ to $0.37$ over
$9\lesssim\log M_\star/M_\odot\lesssim10.7$. Averaging over the two redshift
bins gives $F_{\rm group}=0.30$ at intermediate mass, against $0.16$ when all
masses are included. The preprocessing share itself is nearly the same in both
cases, $f_{\rm preprocessing}=0.58$ at intermediate mass and $0.53$ overall, so
the enhanced group share at intermediate mass does not reflect a stronger
filament effect there.

The decline of $F_{\rm group}$ in the most massive bin
does not mean that massive quenched filament galaxies
avoid groups. About half of them carry a nonzero
membership probability, $53\%$ at $0.4<z<0.8$ and
$47\%$ at $0.8<z<1.2$. Their groups are slightly richer than
those hosting intermediate-mass filament galaxies, with
a mean $\lambda_\star$ of $32$ compared with $25$ at
$0.4<z<0.8$, and they are not located closer to the
nodes, since cluster galaxies make up $18\%$ of their
members compared with $16\%$ at intermediate mass.
However, massive filament galaxies in groups are not
more quenched than those outside groups. At
$0.4<z<0.8$, the quiescent fraction is $0.57$ for the
group members, weighted by $p_{\rm g}$, and $0.65$ for
the non-group galaxies, weighted by $1-p_{\rm g}$. At
$0.8<z<1.2$, both populations have a quiescent fraction
of $0.57$. At these masses most filament galaxies are
already quiescent regardless of group membership,
consistent with the high mass quenching efficiency in
this bin ($\epsilon_{\rm mass}=0.55$ at $0.4<z<0.8$),
so group membership adds no further quenching.

We tested the robustness of $F_{\rm group}$ against the two selections that
define the group sample. Varying the AMICO purity threshold from
$S/N_{\rm nocl}>6$ to $S/N_{\rm nocl}>10$, which reduces the catalog from
$1678$ to $665$ detections and the filament group sample from $346$ to $179$,
changes $F_{\rm group}$ by $0.03$ at intermediate mass, well within
its $1\sigma$ uncertainty, so our measurement is not sensitive to this choice. Removing members of all $1343$ detections, using $p_{\rm any}$ instead of $p_{\rm g}$, gives $F_{\rm group}$ between $0.20$ and $0.41$ at intermediate mass, consistent with the values from filament groups alone.
We then split the filament groups by intrinsic richness $\lambda_\star$, which
sums the membership probabilities of members brighter than $m_\star+1.5$ and
within $R_{200}$ and is therefore a richness estimate comparable across
redshift and a mass proxy calibrated by \citet{Toni2024}. The $228$ groups
with $\lambda_\star\leq15$ give a group share consistent with zero, whereas the $65$ groups with $\lambda_\star>15$
recover the signal at intermediate mass.
The group contribution to filament preprocessing is therefore carried entirely
by the richest group population.

Groups therefore do not dominate the preprocessing at any stellar mass. Even where their contribution peaks, at $9\lesssim\log M_\star/M_\odot\lesssim10.7$,
roughly $30$ percent of the reduction in the star-forming fraction between the
field and filaments is associated with group membership, and the remainder is
associated with the filament environment outside the groups.

\section{Discussion}
\label{sec:discussion}

In this section we first assess the reliability of the cosmic web classification (Section~\ref{sec:disc_env}). We then discuss the redshift dependence of the environmental effect on star formation, the origin of the stellar mass excess of cluster star-forming galaxies, and the role of filament preprocessing in building up the quiescent population.

\subsection{Reliability of the Cosmic Web Classification} \label{sec:disc_env}

The MMF framework we use was introduced by \citet{Aragon2007} for three-dimensional density fields from simulations, and has since been adapted to two-dimensional projected density fields built from photometric redshifts. \citet{Darvish2017} applied a Hessian-based classification to a mass-complete sample ($\log M_\star/M_\odot > 9.6$) in the full COSMOS2015 field out to $z = 1.2$, smoothing over physical scales of 0.25 to 2 Mpc, and \citet{Taamoli2026} extended a similar analysis to $0.4 < z < 4$ using the COSMOS2020 catalog with scales of 0.5 to 4 Mpc. Our classification follows the same general approach and is built on the COSMOS-Web density fields from \citet{Hatamnia2026}, which benefit from deeper mass completeness and more precise photometric redshifts than the earlier studies. Since the reliability of any projected environment measure is set primarily by the redshift precision of the input catalog, these improvements propagate directly into the accuracy of the cluster, filament, and field assignments, and they allow us to push the classification to considerably higher redshifts than previous Hessian-based maps of this field.

The main methodological difference with respect to earlier work is in how the signal thresholds are set. \citet{Darvish2017} adopted the intersection of two power-law fits to the area fraction for the cluster signal and the peak of the structure count for the filament signal, while \citet{Taamoli2026} used the knee of the area-fraction curve together with the structure-count peak. We instead test five pairings of the two criteria and adjudicate between them using the overdensities of the galaxies whose classification is disputed, which provides a physical check that is independent of the threshold construction itself. Testing these alternatives therefore allows us to choose the threshold
definition that gives the most reliable environmental classification for the galaxy evolution analysis in Section~\ref{sec:galaxy_evolution}. These tests are presented in Appendix~\ref{app:thresholds}.

Since the environments in our catalog are identified from projected density fields in redshift slices, they should be interpreted as projected tracers of the underlying cosmic web rather than as direct measurements of the structures’ three-dimensional geometry. \citet{Malavasi2016} showed with mock catalogs that photometric redshifts with $\sigma_{\Delta z/(1+z)} \lesssim 0.01$ are required to recover the most extreme environments reliably, and \citet{Laigle2016} demonstrated with the Horizon-AGN lightcone that COSMOS-quality photometric redshifts produce two-dimensional filaments that closely match their projected three-dimensional counterparts. The COSMOS-Web photometric redshifts place our classification comfortably within this regime.

\subsection{A Redshift-Dependent Environmental Effect on Star Formation}
\label{sec:sfrmassenv}

Previous measurements of SFR as a function of environment have shown different trends depending on whether quiescent galaxies are included. For the full galaxy population, several studies find a strong decrease in average SFR toward denser environments at low redshift, followed by a flattening or reversal at higher redshifts \citep{Scoville2013, Chartab2020, Taamoli2025, Hatamnia2026}. When the analysis is restricted to SFGs, previous studies generally find a much weaker trend. \citet{Darvish2017} reported little dependence of the median SFR of SFGs on cosmic-web environment, while \citet{Taamoli2024} and \citet{Hatamnia2026} found a mild positive correlation between SFR and environmental density. These measurements did not remove the dependence of SFR on stellar mass. Because SFGs in denser environments are typically more massive, their higher
SFR can arise from the dependence of SFR on stellar mass rather than from an
environmental enhancement of star formation. These trends, however, combine
changes in the SFRs of SFGs with their increasing stellar
mass in dense environments. They therefore do not isolate the effect
of environment on star formation.

Our measurement separates these effects by comparing SFGs at fixed stellar mass and redshift. After this correction, the positive SFR--environment relation does not persist at all epochs. At $0.4<z<0.8$, SFGs in filaments and clusters lie below their field counterparts by approximately $11\%$ and $15\%$, respectively, whereas above $z\sim0.8$ the trend reverses and cluster SFGs become enhanced, reaching approximately $16\%$ at $1.2<z<1.8$. The low-redshift suppression was therefore hidden by the larger typical stellar masses of galaxies in dense environments in previous SFG-only measurements that did not control for stellar mass.

We tested this directly by changing the stellar mass range of our sample. At $0.4<z<0.8$, without correcting for stellar mass, the difference in mean $\log{\rm SFR}$ between cluster and field SFGs is $+0.04\pm0.02$~dex for $\log M_\star/M_\odot>8$ and $-0.05\pm0.03$~dex for $\log M_\star/M_\odot>9.6$, as in \citet{Darvish2017}. The difference in median $\log M_\star$ between cluster and field SFGs is $0.15$~dex for $\log M_\star/M_\odot>8$ and $0.05$~dex for $\log M_\star/M_\odot>9.6$. At fixed stellar mass, the difference in mean $\Delta\log{\rm SFR}$ between cluster and field SFGs is between $-0.07$ and $-0.11$~dex for every mass limit. The same galaxies can therefore show opposite SFR--environment trends depending on the mass range considered, which comes from the mass completeness limits of past surveys and contributes to the long-standing disagreement between previous studies.

\citet{Jego2026b} find a similar change of sign in COSMOS-Web, with starburst galaxies lying closer to filaments than mass-matched main-sequence galaxies at $z\gtrsim1$ and farther at lower redshift.
The reversal is consistent with a change in the dominant role of the dense
environment. At high redshift, galaxies are gas rich, with molecular gas
accounting for a large fraction of the baryonic mass of massive SFGs
\citep{Tacconi2010}, and filaments and forming proto-clusters channel cold gas onto
their members along the cosmic web rather than removing it
\citep{Keres2005, Dekel2009}.
Denser environments therefore act as gas suppliers and sustain higher SFRs at
fixed stellar mass. The same behavior is found in
SIMBA, where galaxies in dense regions at $z\sim4$ form stars more efficiently
than those in low-density regions \citep{Ghodsi2024,Jego2026a}. As the structures mature
and a hot intracluster medium assembles, the overall accretion rate declines
and the hot mode becomes relatively more important \citep{Keres2005}, and the
same environments begin to
withhold and remove gas instead of supplying it. Accretion of cold gas onto satellites is increasingly suppressed toward lower
redshift in dense environments \citep{vandeVoort2017}, and the remaining
reservoir is consumed over a depletion timescale, as expected for
strangulation \citep{Peng2015} and overconsumption \citep{McGee2014,
Balogh2016}. This is consistent with the stronger SFR suppression of
satellites and centrals in clusters at $z<1$ reported by \citet{Taamoli2026}.
Ram-pressure stripping \citep{GunnGott1972, Boselli2006} and tidal
interactions and harassment \citep{Moore1999} act in addition in the denser
cores.
In an independent study using SIMBA, \citet{Ghodsi2024} find that the
star-formation efficiency of galaxies with
$9<\log M_\star/M_\odot<10$ is reduced by $\sim0.3$~dex in high-density
regions at $z<1.5$, matching the epoch and the mass range of our suppression.
This transition accounts for the trend we measure at
$0.4<z<0.8$, where the positive SFR--density correlation reported for SFGs
reflects the higher stellar masses of galaxies in the densest regions, whereas
after accounting for stellar mass, SFR is lower in denser environments.

%====================================%====================================%====================================%====================================%====================================

\subsection{Interpreting the Stellar Mass Excess of Cluster Star-Forming Galaxies}
\label{sec:disc_massexcess}
The measured SFR enhancement at fixed stellar mass limits how much of the
cluster mass excess can be attributed to in-situ growth. An enhancement of
$16\%$ maintained over the whole preceding history accumulates no more than $0.06$~dex,
and if in-situ growth were responsible, the excess would be found
in the galaxies forming stars most efficiently for their stellar mass. We
measure a larger excess, and the sSFR split shows that it is carried by the
low-$\mathrm{sSFR}$ galaxies from $z\simeq0.8$ to $z\simeq3.5$.
\citet{Taamoli2026} measured the mass excess quantity in COSMOS2020 with the
same MMF framework and found that the field-to-cluster stellar mass difference,
which reaches $0.3$~dex for centrals at $z<1.2$ in the full population, falls
below $0.05$~dex for central SFGs and is $0.2$~dex for
satellite galaxies. However, their sample is limited to
$\log M_\star/M_\odot\simeq9$ at $z=1$, and
$\log M_\star/M_\odot\simeq10$ at $z=3$, whereas the depth of COSMOS-Web
allows us to study SFGs well below this limit and to higher
redshifts \citep{Shuntov2025}.

Two processes can leave a galaxy with high stellar mass and low current star
formation. Its star formation may have peaked earlier and declined, so that the
mass was assembled in a phase we no longer observe directly from SFR, or the mass may have been
acquired externally through mergers. A past burst can occur during a gas-rich phase when continued gas accretion provides enough fuel to sustain enhanced star formation and build stellar mass rapidly \citep{Keres2005,Tacconi2010}. \citet{ArangoToro2026}
reconstructed non-parametric star-formation histories for COSMOS-Web galaxies
and compared group members from \citet{Toni2025GG} with field galaxies matched in stellar mass and redshift, 
finding that group galaxies formed stars more rapidly at early lookback times before falling below the field near the observed epoch, and that
the assembly time $t_{50}$ increases toward the group center. Galaxies in dense environments therefore reach a given stellar mass earlier and
are observed after their star formation has declined, which is also what we measure for the low-$\mathrm{sSFR}$ galaxies in clusters. 

Mergers can contribute to stellar mass assembly by adding the existing stellar mass of the companion and by triggering additional star formation during the interaction \citep{Patton2013}. In overdense regions, a higher merger fraction has been reported in the SSA22 protocluster, suggesting that mergers may contribute to the accelerated growth of galaxies in dense environments \citep{Hine2016}. Enhanced close companion fractions in Hyperion proto-supercluster similarly indicate increased merger and interaction activity in a forming overdense structure \citep{Giddings2026}. However, distinguishing mass growth through mergers from earlier bursts requires both morphological information and SFHs across environment and redshift.

%====================================%====================================%====================================%====================================%====================================

\subsection{Filament Preprocessing and the Build-Up of Quiescent Galaxies}
\label{sec:discussion_preprocessing}

The overall balance we find between mass and environmental quenching agrees well with previous measurements based on the \citet{Peng2010} formalism. In the CANDELS fields, \citet{Chartab2020} found that environmental quenching is more efficient than mass quenching for low-mass galaxies ($M_\star \lesssim 10^{10}\,M_\odot$) at $z \lesssim 1.2$, while mass quenching dominates for massive galaxies. This was supported by \citet{Taamoli2025} with COSMOS2020, and by \citet{Hatamnia2026} in the COSMOS-Web field using overdensity values. Our results reproduce this division using cosmic web environments rather than density percentiles, with environmental quenching dominating at low mass for $z < 1.2$ and mass quenching dominating at high mass at $1.2 < z < 1.8$. 

Independent measurements in the same field support this picture through entirely different methods. \citet{Paquereau2026} used clustering of star-forming and quiescent galaxies in COSMOS-Web and found that low-mass quiescent galaxies are the most strongly clustered population at $z \leq 2$. This points to environmental quenching of low-mass galaxies at $z \leq 2$ that appears to vanish between $z \simeq 5$ and $z \simeq 2$, in agreement with the redshift decline of our total environmental efficiency. At the group scale, \citet{Toni2026} found that the quiescent population in galaxy groups builds up steadily from $z \simeq 1.5$--$2$ toward lower redshift, with faster and earlier growth in the richest systems, and \citet{Ghaffari2026} found from the richest groups that mass-dependent quenching dominates at the high-mass end while environment-driven quenching shapes lower-mass systems.

Our decomposition of the environmental effect into filament and cluster stages can be compared most directly with \citet{Sarron2019}. They reconstruct filaments connected to AMASCFI clusters over the 154~deg$^2$ of the CFHTLS at $0.15 < z < 0.7$ using DisPerSE reconstructions in photometric redshift slices. Their survey strategy, filament-finding method, resolution, and selection differ from ours, and their filaments are by construction attached to detected clusters while the ones presented in this paper are identified independently across the field, so the two measurements probe preprocessing in different ways rather than one superseding the other. Their higher-redshift bin, $0.4 < z < 0.7$, overlaps our $0.4 < z < 0.8$ bin, and over their full redshift range they find that the fraction of passive galaxies is elevated in filaments relative to isotropically selected infall regions, which matches the positive field-to-filament efficiency we measure at the same epoch. The fixed-mass result of \citet{Laigle2016}, that passive galaxies at $0.5 < z < 0.9$ in COSMOS lie closer to filament spines independently of the local density, and the elevated quenched fractions in filaments found by \citet{Salerno2019}, point in the same direction.

The preprocessing share we measure, roughly half of the total environmental effect at $z \lesssim 1.2$, decreasing toward the highest stellar masses, quantifies how much of the environmental quenching is already in place before galaxies reach clusters. A plausible site for this preprocessing is the groups embedded in filaments. \citet{Sarron2019} noted that most groups not located at the nodes of their reconstruction lie inside filaments, and \citet{Wetzel2013} showed that
satellite quenching in groups can occur after a delay followed by rapid
quenching, providing a natural mechanism for preprocessing in such systems. Consistent with this, \citet{Toni2026} found that X-ray faint groups, which preferentially reside in filaments rather than nodes, have lower quiescent fractions than X-ray bright ones, as expected if galaxies accreted from filaments are only partially processed. At $z > 1.2$ our field-to-filament efficiency is consistent with zero and the environmental effect is confined to the cluster stage at high mass, consistent with the weaker environmental clustering at early times \citep{Paquereau2026}, suggesting that filaments had not yet developed the
conditions needed for quenching. \citet{Ando2026} similarly find that quenching before cluster infall,
which they associate with preprocessing in large-scale filamentary structures,
can dominate over quenching within the cluster halo at $z>1$.

\section{Summary} \label{sec:summary}

In this study, we assign galaxies in the COSMOS-Web field to cluster, filament,
and field environments by applying a Multi-scale Morphology Filter to the density maps of \citet{Hatamnia2026}. The Hessian of the density field, computed over physical scales of $0.4$ to $5.0$~Mpc in each redshift slice, separates compact, isotropic curvature from elongated, filamentary curvature, allowing us to assign a cluster and filament signal to each galaxy. The resulting catalog assigns $\sim157,000$ galaxies at $0.4 \lesssim z \lesssim 5.5$ to different cosmic web components.
This classification allows us to study how galaxy evolution takes place in different parts of the cosmic web, which is not possible with a density field alone, since separating filaments from clusters is needed to measure how much of the environmental effect is already present in filaments.
We use this classification to study how galaxy star formation, stellar mass
assembly, and quenching evolve across cluster, filament, and field environments.

Our main results are summarized as follows:

\begin{enumerate}

\item The adopted environment classification places $14{,}926$ galaxies ($9.5\%$) in clusters, $41{,}926$ ($26.6\%$) in filaments, and $100{,}549$ ($63.9\%$) in the field.

\item At fixed stellar mass, SFRs in SFGs show a mild dependence on
cosmic web environment, with the sign of the trend changing with redshift.
At $0.4<z<0.8$, SFGs in filaments and clusters have SFRs $11\%$ and $15\%$ below those of their field counterparts, respectively.
Above $z\sim0.8$ the trend reverses, with the cluster enhancement reaching
$\sim16\%$ at $1.2<z<1.8$. Filaments follow the same reversal at weaker
amplitude, consistent with their role as transitional regions. This result suggests that the disagreement among previous studies on the SFR--environment trend could be explained by their mass selection.

\item The stellar mass excess of cluster SFGs is not primarily
associated with ongoing star-forming activity. From $z\simeq0.8$ to
$z\simeq3.5$, the cluster-to-field mass excess is larger for low-sSFR galaxies
than for high-sSFR galaxies by $0.12$ to $0.25$~dex, with the two populations
converging at higher redshift. This favors external or earlier growth channels,
such as mergers and earlier bursts, over ongoing in-situ star formation as the
origin of the excess.

\item Mass quenching rises steeply above $\log M_\star/M_\odot\simeq10$ at all
epochs, while environmental quenching is already effective at low mass at
$z<1.2$ and becomes weaker toward higher redshift. Environmental quenching
dominates for low-mass galaxies at $z<1.2$, whereas mass quenching is the
stronger channel at high mass at higher redshifts.

\item A large fraction of the environmental quenching is already in place before galaxies reach clusters. At $z\lesssim1.2$, the field-to-filament efficiency is positive and the preprocessing share reaches $53$ percent when averaged over mass.

\item Groups located in filaments contribute a modest, mass-dependent share of the filament preprocessing. Using the membership probabilities of the $293$ group detections assigned to filaments, we find that groups account for $\sim30$ percent of the filament preprocessing at intermediate masses ($8.9\lesssim\log M_\star/M_\odot\lesssim10.7$), and $\sim6$ percent of the total field-to-cluster environmental effect, most of which comes from the richest groups ($\lambda_*>15$). This shows that the bulk of the preprocessing takes place in the extended filament environment outside the detected groups.

\end{enumerate}

These results are made possible by the depth, photometric-redshift precision, and contiguous JWST coverage of COSMOS-Web, which extend the Hessian-based cosmic-web classification to $z\sim5.5$ and to the low stellar masses where the environmental signal is strongest. The environment catalog and density maps used in this work are publicly available to the community for future studies of galaxy evolution across the cosmic web through cosmic history (\textit{GitHub}: \href{https://github.com/hhatam/CosmicWeb}{hhatam/CosmicWeb}). This catalog also identifies the dense structures where future spectroscopic follow-up can confirm these photometry-based trends.

\begin{acknowledgments}
This publication was made possible through the support of Grant 63667 from the John Templeton Foundation. The opinions expressed in this publication are those of the author(s) and do not necessarily reflect the views of the John Templeton Foundation. This work is based in part on observations made with the NASA/ESA/CSA James Webb Space Telescope. The data were obtained from the Mikulski Archive for Space Telescopes at the Space Telescope Science Institute, which is operated by the Association of Universities for Research in Astronomy, Inc., under NASA contract NAS 5-03127 for JWST. These observations are associated with program \#1727 (COSMOS-Web).
\end{acknowledgments}

\appendix
\restartappendixnumbering
\section{Tests of Alternative Threshold Criteria} \label{app:thresholds}
The two criteria described in Section~\ref{sec:methods} can be assigned to the cluster and
filament signals in more than one way. To determine which combination of criteria is best suited to our sample, we
test different pairings of the area-fraction and structure-count criteria for the cluster and filament signals.
We evaluate five different scenarios that differ in how each
criterion is assigned to the cluster and filament signals.
\begin{itemize}
\item \textbf{Method~A} applies the area-fraction knee to
the cluster signal and structure-count peak to the filament signal.
\item \textbf{Method~B} applies the structure-count peak to both the
cluster and the filament signal.
\item \textbf{Method~C} applies the area-fraction knee to both the cluster
and the filament signal.
\item \textbf{Method~D} applies the structure-count peak to the cluster
signal and area-fraction knee to the filament signal.
\item \textbf{Method~E} replaces the cluster knee with the intersection of
two-power-law fits to $A(<S)$, where the two power laws describe the background and the structure regimes of the curve and their crossing point locates the same break, and keeps the structure-count peak for the
filament signal.
\end{itemize}

\begin{figure}
    \centering
\includegraphics[width=\textwidth,height=\textheight,keepaspectratio]{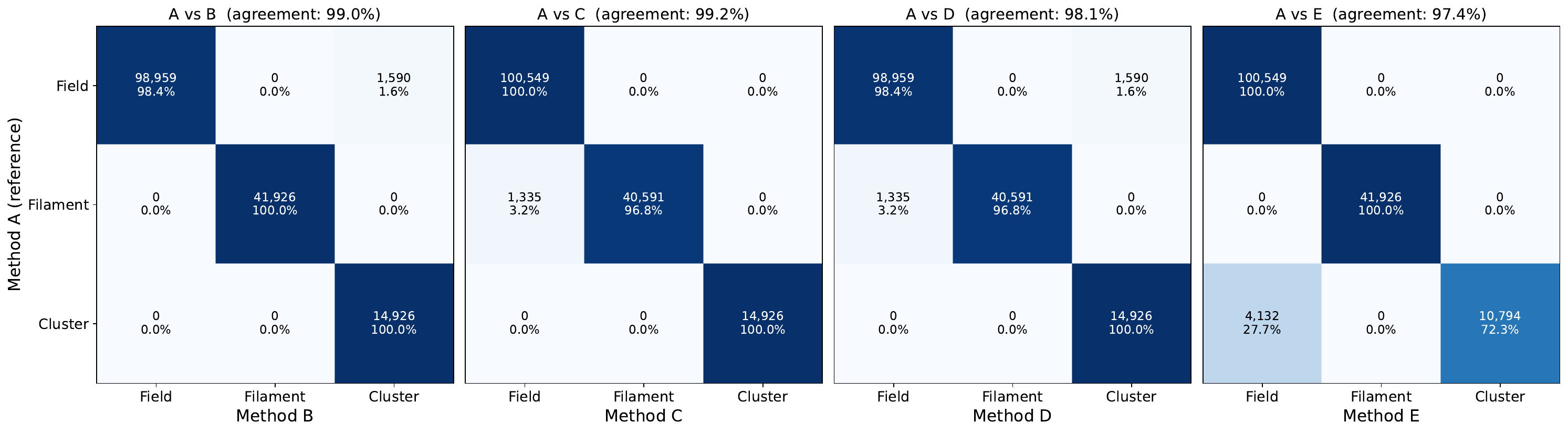}
\caption{Confusion matrices of the four alternative threshold methods
(B--E) against the adopted Method~A, for galaxies at $0.4<z<5.5$. Rows give the
Method~A class and columns the alternative.}
    \label{fig:confusion}
\end{figure}

Method~A is the one adopted throughout the paper. All five scenarios use the same signal maps,
and for each scenario we determine both thresholds in every slice and fit them with the same
linear relation in redshift. The alternative scenarios return broadly similar fractions,
ranging from $6.9$ to $10.5\%$ for clusters, $25.8$ to $26.6\%$ for filaments, and $62.9$ to $66.5\%$ for the field.
To compare the scenarios galaxy-by-galaxy we construct confusion matrices of
each alternative against Method~A (Figure~\ref{fig:confusion}). The overall
agreement is high in every case ($99.0\%$ for B, $99.2\%$ for C, $98.1\%$ for D, and $97.4\%$ for E), and the disagreements are mostly concentrated in a
single dominant off-diagonal cell per scenario, except for Method~D, which combines the changes of B and C.

\begin{figure}
    \centering
    \includegraphics[width=\textwidth,height=\textheight,keepaspectratio]{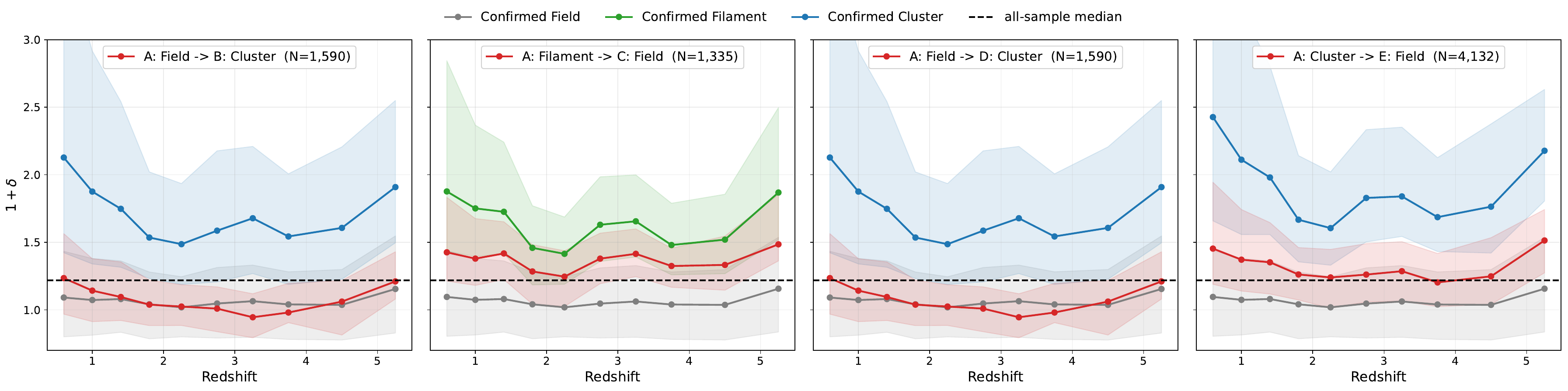}
\caption{Overdensity $1+\delta$ versus redshift for the galaxies whose
classification is disputed between Method~A and each alternative (red),
compared with the populations both methods agree on. In every
comparison the disputed galaxies are denser than the field population and follow the class assigned
by Method~A rather than the class assigned by the alternative. Shaded bands
show the $16$--$84$th percentile range and the dashed line marks the
all-sample median.}
    \label{fig:density_disputed}
\end{figure}

The confusion matrices alone cannot determine which method is most appropriate. We therefore compare the overdensity of the disputed galaxies with the
overdensities of the two populations both methods agree on.
For each comparison we measure the overdensity $1+\delta$ as a function
of redshift for three populations, namely galaxies that both scenarios agree
on for the source class, galaxies they agree on as the target class, and
the disputed galaxies reassigned by the alternative, and this is shown in Figure~\ref{fig:density_disputed}. In every case, the disputed galaxies have overdensities closer to the
population assigned by Method~A than to the population assigned by the
alternative methods. The $1{,}590$ galaxies that Methods~B and D reclassify
from field to cluster have a median $1+\delta = 1.10$, close to the
field population ($1.06$) and far below the cluster population ($1.70$).
Similarly, the $1{,}335$ galaxies that Methods~C and D move from filament
to field have a median $1+\delta = 1.34$, above the field median and closer
to the filament population. The $4{,}132$ galaxies that Method~E moves from
cluster to field have a median $1+\delta = 1.32$,
close to the all-sample median ($1.22$) and far below the cluster population ($1.90$). These comparisons support Method~A as the adopted threshold
method, since the disputed galaxies more closely follow the overdensity
distribution of the Method~A class.

\bibliography{refrences}{}

\begin{thebibliography}{}
\expandafter\ifx\csname natexlab\endcsname\relax\def\natexlab#1{#1}\fi
\providecommand{\url}[1]{\href{#1}{#1}}
\providecommand{\dodoi}[1]{doi:~\href{http://doi.org/#1}{\nolinkurl{#1}}}
\providecommand{\doeprint}[1]{\href{http://ascl.net/#1}{\nolinkurl{http://ascl.net/#1}}}
\providecommand{\doarXiv}[1]{\href{https://arxiv.org/abs/#1}{\nolinkurl{https://arxiv.org/abs/#1}}}

% type= article
\bibitem[{I.~S. Abramson(1982)Abramson}]{Abramson1982}
Abramson, I.~S. 1982, \bibinfo{title}{On Bandwidth Variation in Kernel Estimates---A Square-Root Law,} The Annals of Statistics, 10, 1217, \dodoi{10.1214/aos/1176345986}

% type= article
\bibitem[{M. {Ando} {et~al.}(2026){Ando}, {Shimasaku}, {Ito}, {Tanaka}, \& {Matsui}}]{Ando2026}
{Ando}, M., {Shimasaku}, K., {Ito}, K., {Tanaka}, T.~S., \& {Matsui}, S. 2026, \bibinfo{title}{{Anisotropic quenching beyond $z=1$ and its implications for preprocessing around high-redshift galaxy clusters},} arXiv e-prints, arXiv:2606.23790, \dodoi{10.48550/arXiv.2606.23790}

% type= article
\bibitem[{M.~A. {Arag{\'o}n-Calvo} {et~al.}(2007){Arag{\'o}n-Calvo}, {Jones}, {van de Weygaert}, \& {van der Hulst}}]{Aragon2007}
{Arag{\'o}n-Calvo}, M.~A., {Jones}, B.~J.~T., {van de Weygaert}, R., \& {van der Hulst}, J.~M. 2007, \bibinfo{title}{{The multiscale morphology filter: identifying and extracting spatial patterns in the galaxy distribution},} \aap, 474, 315, \dodoi{10.1051/0004-6361:20077880}

% type= article
\bibitem[{R.~C. {Arango-Toro} {et~al.}(2026){Arango-Toro}, {Laigle}, {Lewis}, {Joly}, {Toni}, {Casey}, {Kartaltepe}, {Ilbert}, {Shuntov}, {Akins}, {Paquereau}, {Dubois}, {Franco}, {Mamon}, {Aufort}, {Faisst}, {Ghaffari}, {Gozaliasl}, {Hatamnia}, {Hirschmann}, {Huertas-Company}, {Koekemoer}, {Laishram}, {Le Borgne}, {Leroy}, {McCracken}, {Moscardini}, {Nu{\~n}ez-Casti{\~n}eyra}, {Rhee}, {Samir}, {Trebitsch}, \& {Tresse}}]{ArangoToro2026}
{Arango-Toro}, R.~C., {Laigle}, C., {Lewis}, J., {et~al.} 2026, \bibinfo{title}{{COSMOS-Web: From early star-formation enhancement to late suppression in galaxy groups},} arXiv e-prints, arXiv:2608.26348, \dodoi{10.48550/arXiv.2608.26348}

% type= article
\bibitem[{I.~K. {Baldry} {et~al.}(2006){Baldry}, {Balogh}, {Bower}, {Glazebrook}, {Nichol}, {Bamford}, \& {Budavari}}]{Baldry2006}
{Baldry}, I.~K., {Balogh}, M.~L., {Bower}, R.~G., {et~al.} 2006, \bibinfo{title}{{Galaxy bimodality versus stellar mass and environment},} \mnras, 373, 469, \dodoi{10.1111/j.1365-2966.2006.11081.x}

% type= article
\bibitem[{M.~L. {Balogh} {et~al.}(2016){Balogh}, {McGee}, {Mok}, {Muzzin}, {van der Burg}, {Bower}, {Finoguenov}, {Hoekstra}, {Lidman}, {Mulchaey}, {Noble}, {Parker}, {Tanaka}, {Wilman}, {Webb}, {Wilson}, \& {Yee}}]{Balogh2016}
{Balogh}, M.~L., {McGee}, S.~L., {Mok}, A., {et~al.} 2016, \bibinfo{title}{{Evidence for a change in the dominant satellite galaxy quenching mechanism at z = 1},} \mnras, 456, 4364, \dodoi{10.1093/mnras/stv2949}

% type= article
\bibitem[{S.~P. {Bamford} {et~al.}(2009){Bamford}, {Nichol}, {Baldry}, {Land}, {Lintott}, {Schawinski}, {Slosar}, {Szalay}, {Thomas}, {Torki}, {Andreescu}, {Edmondson}, {Miller}, {Murray}, {Raddick}, \& {Vandenberg}}]{Bamford2009}
{Bamford}, S.~P., {Nichol}, R.~C., {Baldry}, I.~K., {et~al.} 2009, \bibinfo{title}{{Galaxy Zoo: the dependence of morphology and colour on environment*},} \mnras, 393, 1324, \dodoi{10.1111/j.1365-2966.2008.14252.x}

% type= article
\bibitem[{F. {Bellagamba} {et~al.}(2018){Bellagamba}, {Roncarelli}, {Maturi}, \& {Moscardini}}]{Bellagamba2018}
{Bellagamba}, F., {Roncarelli}, M., {Maturi}, M., \& {Moscardini}, L. 2018, \bibinfo{title}{{AMICO: optimized detection of galaxy clusters in photometric surveys},} \mnras, 473, 5221, \dodoi{10.1093/mnras/stx2701}

% type= article
\bibitem[{J.~R. {Bond} {et~al.}(1996){Bond}, {Kofman}, \& {Pogosyan}}]{Bond1996}
{Bond}, J.~R., {Kofman}, L., \& {Pogosyan}, D. 1996, \bibinfo{title}{{How filaments of galaxies are woven into the cosmic web},} \nat, 380, 603, \dodoi{10.1038/380603a0}

% type= article
\bibitem[{A. {Boselli} \& G. {Gavazzi}(2006){Boselli} \& {Gavazzi}}]{Boselli2006}
{Boselli}, A., \& {Gavazzi}, G. 2006, \bibinfo{title}{{Environmental Effects on Late-Type Galaxies in Nearby Clusters},} \pasp, 118, 517, \dodoi{10.1086/500691}

% type= article
\bibitem[{M. {Brinch} {et~al.}(2023){Brinch}, {Greve}, {Weaver}, {Brammer}, {Ilbert}, {Shuntov}, {Jin}, {Liu}, {Gim{\'e}nez-Arteaga}, {Casey}, {Davidson}, {Fujimoto}, {Koekemoer}, {Kokorev}, {Magdis}, {McCracken}, {McPartland}, {Mobasher}, {Sanders}, {Toft}, {Valentino}, {Zamorani}, {Zavala}, \& {Cosmos Team}}]{Brinch2023}
{Brinch}, M., {Greve}, T.~R., {Weaver}, J.~R., {et~al.} 2023, \bibinfo{title}{{COSMOS2020: Identification of High-z Protocluster Candidates in COSMOS},} \apj, 943, 153, \dodoi{10.3847/1538-4357/ac9d96}

% type= article
\bibitem[{K. {Bundy} {et~al.}(2009){Bundy}, {Fukugita}, {Ellis}, {Targett}, {Belli}, \& {Kodama}}]{Bundy2009}
{Bundy}, K., {Fukugita}, M., {Ellis}, R.~S., {et~al.} 2009, \bibinfo{title}{{The Greater Impact of Mergers on the Growth of Massive Galaxies: Implications for Mass Assembly and Evolution since z sime 1},} \apj, 697, 1369, \dodoi{10.1088/0004-637X/697/2/1369}

% type= article
\bibitem[{P. {Capak} {et~al.}(2007){Capak}, {Abraham}, {Ellis}, {Mobasher}, {Scoville}, {Sheth}, \& {Koekemoer}}]{Capak2007}
{Capak}, P., {Abraham}, R.~G., {Ellis}, R.~S., {et~al.} 2007, \bibinfo{title}{{The Effects of Environment on Morphological Evolution at 0<z<1.2 in the COSMOS Survey},} \apjs, 172, 284, \dodoi{10.1086/518424}

% type= article
\bibitem[{C.~M. {Casey}(2016){Casey}}]{Casey2016}
{Casey}, C.~M. 2016, \bibinfo{title}{{The Ubiquity of Coeval Starbursts in Massive Galaxy Cluster Progenitors},} \apj, 824, 36, \dodoi{10.3847/0004-637X/824/1/36}

% type= article
\bibitem[{C.~M. {Casey} {et~al.}(2023){Casey}, {Kartaltepe}, {Drakos}, {Franco}, {Harish}, {Paquereau}, {Ilbert}, {Rose}, {Cox}, {Nightingale}, {Robertson}, {Silverman}, {Koekemoer}, {Massey}, {McCracken}, {Rhodes}, {Akins}, {Allen}, {Amvrosiadis}, {Arango-Toro}, {Bagley}, {Bongiorno}, {Capak}, {Champagne}, {Chartab}, {Ch{\'a}vez Ortiz}, {Chworowsky}, {Cooke}, {Cooper}, {Darvish}, {Ding}, {Faisst}, {Finkelstein}, {Fujimoto}, {Gentile}, {Gillman}, {Gould}, {Gozaliasl}, {Hayward}, {He}, {Hemmati}, {Hirschmann}, {Jahnke}, {Jin}, {Khostovan}, {Kokorev}, {Lambrides}, {Laigle}, {Larson}, {Leung}, {Liu}, {Liaudat}, {Long}, {Magdis}, {Mahler}, {Mainieri}, {Manning}, {Maraston}, {Martin}, {McCleary}, {McKinney}, {McPartland}, {Mobasher}, {Pattnaik}, {Renzini}, {Rich}, {Sanders}, {Sattari}, {Scognamiglio}, {Scoville}, {Sheth}, {Shuntov}, {Sparre}, {Suzuki}, {Talia}, {Toft}, {Trakhtenbrot}, {Urry}, {Valentino}, {Vanderhoof}, {Vardoulaki}, {Weaver}, {Whitaker}, {Wilkins}, {Yang}, \& {Zavala}}]{Casey2023}
{Casey}, C.~M., {Kartaltepe}, J.~S., {Drakos}, N.~E., {et~al.} 2023, \bibinfo{title}{{COSMOS-Web: An Overview of the JWST Cosmic Origins Survey},} \apj, 954, 31, \dodoi{10.3847/1538-4357/acc2bc}

% type= article
\bibitem[{G. {Chabrier}(2003){Chabrier}}]{Chabrier2003}
{Chabrier}, G. 2003, \bibinfo{title}{{Galactic Stellar and Substellar Initial Mass Function},} \pasp, 115, 763, \dodoi{10.1086/376392}

% type= article
\bibitem[{N. {Chartab} {et~al.}(2020){Chartab}, {Mobasher}, {Darvish}, {Finkelstein}, {Guo}, {Kodra}, {Lee}, {Newman}, {Pacifici}, {Papovich}, {Sattari}, {Shahidi}, {Dickinson}, {Faber}, {Ferguson}, {Giavalisco}, \& {Jafariyazani}}]{Chartab2020}
{Chartab}, N., {Mobasher}, B., {Darvish}, B., {et~al.} 2020, \bibinfo{title}{{Large-scale Structures in the CANDELS Fields: The Role of the Environment in Star Formation Activity},} \apj, 890, 7, \dodoi{10.3847/1538-4357/ab61fd}

% type= article
\bibitem[{M. {Colless} {et~al.}(2001){Colless}, {Dalton}, {Maddox}, {Sutherland}, {Norberg}, {Cole}, {Bland-Hawthorn}, {Bridges}, {Cannon}, {Collins}, {Couch}, {Cross}, {Deeley}, {De Propris}, {Driver}, {Efstathiou}, {Ellis}, {Frenk}, {Glazebrook}, {Jackson}, {Lahav}, {Lewis}, {Lumsden}, {Madgwick}, {Peacock}, {Peterson}, {Price}, {Seaborne}, \& {Taylor}}]{Colless2001}
{Colless}, M., {Dalton}, G., {Maddox}, S., {et~al.} 2001, \bibinfo{title}{{The 2dF Galaxy Redshift Survey: spectra and redshifts},} \mnras, 328, 1039, \dodoi{10.1046/j.1365-8711.2001.04902.x}

% type= article
\bibitem[{M.~C. {Cooper} {et~al.}(2008){Cooper}, {Newman}, {Weiner}, {Yan}, {Willmer}, {Bundy}, {Coil}, {Conselice}, {Davis}, {Faber}, {Gerke}, {Guhathakurta}, {Koo}, \& {Noeske}}]{Cooper2008}
{Cooper}, M.~C., {Newman}, J.~A., {Weiner}, B.~J., {et~al.} 2008, \bibinfo{title}{{The DEEP2 Galaxy Redshift Survey: the role of galaxy environment in the cosmic star formation history},} \mnras, 383, 1058, \dodoi{10.1111/j.1365-2966.2007.12613.x}

% type= article
\bibitem[{J. {Coupon} {et~al.}(2018){Coupon}, {Czakon}, {Bosch}, {Komiyama}, {Medezinski}, {Miyazaki}, \& {Oguri}}]{Coupon2018}
{Coupon}, J., {Czakon}, N., {Bosch}, J., {et~al.} 2018, \bibinfo{title}{{The bright-star masks for the HSC-SSP survey},} \pasj, 70, S7, \dodoi{10.1093/pasj/psx047}

% type= article
\bibitem[{B. {Darvish} {et~al.}(2017){Darvish}, {Mobasher}, {Martin}, {Sobral}, {Scoville}, {Stroe}, {Hemmati}, \& {Kartaltepe}}]{Darvish2017}
{Darvish}, B., {Mobasher}, B., {Martin}, D.~C., {et~al.} 2017, \bibinfo{title}{{Cosmic Web of Galaxies in the COSMOS Field: Public Catalog and Different Quenching for Centrals and Satellites},} \apj, 837, 16, \dodoi{10.3847/1538-4357/837/1/16}

% type= article
\bibitem[{B. {Darvish} {et~al.}(2016){Darvish}, {Mobasher}, {Sobral}, {Rettura}, {Scoville}, {Faisst}, \& {Capak}}]{Darvish2016}
{Darvish}, B., {Mobasher}, B., {Sobral}, D., {et~al.} 2016, \bibinfo{title}{{The Effects of the Local Environment and Stellar Mass on Galaxy Quenching to z {\ensuremath{\sim}} 3},} \apj, 825, 113, \dodoi{10.3847/0004-637X/825/2/113}

% type= article
\bibitem[{B. {Darvish} {et~al.}(2015){Darvish}, {Mobasher}, {Sobral}, {Scoville}, \& {Aragon-Calvo}}]{Darvish2015}
{Darvish}, B., {Mobasher}, B., {Sobral}, D., {Scoville}, N., \& {Aragon-Calvo}, M. 2015, \bibinfo{title}{{A Comparative Study of Density Field Estimation for Galaxies: New Insights into the Evolution of Galaxies with Environment in COSMOS out to z{\ensuremath{\sim}}3},} \apj, 805, 121, \dodoi{10.1088/0004-637X/805/2/121}

% type= article
\bibitem[{V. {de Lapparent} {et~al.}(1986){de Lapparent}, {Geller}, \& {Huchra}}]{deLapparent1986}
{de Lapparent}, V., {Geller}, M.~J., \& {Huchra}, J.~P. 1986, \bibinfo{title}{{A Slice of the Universe},} \apjl, 302, L1, \dodoi{10.1086/184625}

% type= article
\bibitem[{A. {Dekel} {et~al.}(2009){Dekel}, {Birnboim}, {Engel}, {Freundlich}, {Goerdt}, {Mumcuoglu}, {Neistein}, {Pichon}, {Teyssier}, \& {Zinger}}]{Dekel2009}
{Dekel}, A., {Birnboim}, Y., {Engel}, G., {et~al.} 2009, \bibinfo{title}{{Cold streams in early massive hot haloes as the main mode of galaxy formation},} \nat, 457, 451, \dodoi{10.1038/nature07648}

% type= article
\bibitem[{D. {Elbaz} {et~al.}(2007){Elbaz}, {Daddi}, {Le Borgne}, {Dickinson}, {Alexander}, {Chary}, {Starck}, {Brandt}, {Kitzbichler}, {MacDonald}, {Nonino}, {Popesso}, {Stern}, \& {Vanzella}}]{Elbaz2007}
{Elbaz}, D., {Daddi}, E., {Le Borgne}, D., {et~al.} 2007, \bibinfo{title}{{The reversal of the star formation-density relation in the distant universe},} \aap, 468, 33, \dodoi{10.1051/0004-6361:20077525}

% type= article
\bibitem[{S.~L. {Ellison} {et~al.}(2013){Ellison}, {Mendel}, {Patton}, \& {Scudder}}]{Ellison2013}
{Ellison}, S.~L., {Mendel}, J.~T., {Patton}, D.~R., \& {Scudder}, J.~M. 2013, \bibinfo{title}{{Galaxy pairs in the Sloan Digital Sky Survey - VIII. The observational properties of post-merger galaxies},} \mnras, 435, 3627, \dodoi{10.1093/mnras/stt1562}

% type= article
\bibitem[{A.~C. {Fabian}(2012){Fabian}}]{Fabian2012}
{Fabian}, A.~C. 2012, \bibinfo{title}{{Observational Evidence of Active Galactic Nuclei Feedback},} \araa, 50, 455, \dodoi{10.1146/annurev-astro-081811-125521}

% type= article
\bibitem[{M. {Franco} {et~al.}(2025){Franco}, {Casey}, {Koekemoer}, {Liu}, {Bagley}, {McCracken}, {Kartaltepe}, {Akins}, {Ilbert}, {Shuntov}, {Harish}, {Robertson}, {Arango-Toro}, {Battisti}, {Chartab}, {Drakos}, {Faisst}, {Flayhart}, {Gozaliasl}, {Hirschmann}, {Massey}, {Rhodes}, {Sattari}, {Scognamiglio}, {Weaver}, {Yang}, {Zavala}, {Berman}, {Gentile}, {Gillman}, {Long}, {Magdis}, {McCleary}, {McKinney}, {Mobasher}, {Paquereau}, {Rest}, {Sanders}, {Toft}, \& {Yu}}]{Franco2025}
{Franco}, M., {Casey}, C.~M., {Koekemoer}, A.~M., {et~al.} 2025, \bibinfo{title}{{COSMOS-Web: Comprehensive Data Reduction for Wide-Area JWST NIRCam Imaging},} arXiv e-prints, arXiv:2506.03256, \dodoi{10.48550/arXiv.2506.03256}

% type= inproceedings
\bibitem[{A. Frangi {et~al.}(1998)Frangi, Niessen, Vincken, \& Viergever}]{Frangi1998}
Frangi, A., Niessen, W., Vincken, K., \& Viergever, M. 1998, \bibinfo{title}{Multiscale vessel enhancement filtering,} in Medical Image Computing and Computer-Assisted Intervention -- MICCAI 1998 - 1st International Conference, Proceedings, ed. W.~Wells, A.~Colchester, \& S.~Delp, Lecture Notes in Computer Science (including subseries Lecture Notes in Artificial Intelligence and Lecture Notes in Bioinformatics) (Italy: Springer-Verlag Italia), 130--137, \dodoi{10.1007/bfb0056195}

% type= article
\bibitem[{Z. {Ghaffari} {et~al.}(2026){Ghaffari}, {Gozaliasl}, {Biviano}, {Mamon}, {Toni}, {Taamoli}, {Maturi}, {Moscardini}, {Zacchei}, {Gentile}, {Haas}, {Akins}, {Arango-Toro}, {Cheng}, {Casey}, {Franco}, {Harish}, {Hatamnia}, {Ilbert}, {Kartaltepe}, {Khostovan}, {Koekemoer}, {Liu}, {McCracken}, {McKinney}, {Rhodes}, {Robertson}, {Shuntov}, \& {Yang}}]{Ghaffari2026}
{Ghaffari}, Z., {Gozaliasl}, G., {Biviano}, A., {et~al.} 2026, \bibinfo{title}{{Star formation quenching precedes morphological transformation in COSMOS-Web's richest galaxy groups},} \aap, 708, A129, \dodoi{10.1051/0004-6361/202558283}

% type= article
\bibitem[{L. {Ghodsi} {et~al.}(2024){Ghodsi}, {Man}, {Donevski}, {Dav{\'e}}, {Lim}, {Lovell}, \& {Narayanan}}]{Ghodsi2024}
{Ghodsi}, L., {Man}, A. W.~S., {Donevski}, D., {et~al.} 2024, \bibinfo{title}{{Star formation efficiency across large-scale galactic environments},} \mnras, 528, 4393, \dodoi{10.1093/mnras/stae279}

% type= article
\bibitem[{F. {Giddings} {et~al.}(2026){Giddings}, {Lemaux}, {Forrest}, {Shen}, {Sikorski}, {Gal}, {Cucciati}, {Golden-Marx}, {Hu}, {Ronayne}, {Shah}, {Amor{\'\i}n}, {Bardelli}, {Baxter}, {Cassar{\`a}}, {De Lucia}, {Fontanot}, {Gururajan}, {Hathi}, {Hirschmann}, {Hung}, {Lubin}, {Sanders}, {Vergani}, {Xie}, \& {Zucca}}]{Giddings2026}
{Giddings}, F., {Lemaux}, B.~C., {Forrest}, B., {et~al.} 2026, \bibinfo{title}{{The HST-Hyperion Survey: Companion fraction and overdensity in a z {\ensuremath{\sim}} 2.5 proto-supercluster},} \aap, 706, A55, \dodoi{10.1051/0004-6361/202554407}

% type= article
\bibitem[{N.~A. {Grogin} {et~al.}(2011){Grogin}, {Kocevski}, {Faber}, {Ferguson}, {Koekemoer}, {Riess}, {Acquaviva}, {Alexander}, {Almaini}, {Ashby}, {Barden}, {Bell}, {Bournaud}, {Brown}, {Caputi}, {Casertano}, {Cassata}, {Castellano}, {Challis}, {Chary}, {Cheung}, {Cirasuolo}, {Conselice}, {Roshan Cooray}, {Croton}, {Daddi}, {Dahlen}, {Dav{\'e}}, {de Mello}, {Dekel}, {Dickinson}, {Dolch}, {Donley}, {Dunlop}, {Dutton}, {Elbaz}, {Fazio}, {Filippenko}, {Finkelstein}, {Fontana}, {Gardner}, {Garnavich}, {Gawiser}, {Giavalisco}, {Grazian}, {Guo}, {Hathi}, {H{\"a}ussler}, {Hopkins}, {Huang}, {Huang}, {Jha}, {Kartaltepe}, {Kirshner}, {Koo}, {Lai}, {Lee}, {Li}, {Lotz}, {Lucas}, {Madau}, {McCarthy}, {McGrath}, {McIntosh}, {McLure}, {Mobasher}, {Moustakas}, {Mozena}, {Nandra}, {Newman}, {Niemi}, {Noeske}, {Papovich}, {Pentericci}, {Pope}, {Primack}, {Rajan}, {Ravindranath}, {Reddy}, {Renzini}, {Rix}, {Robaina}, {Rodney}, {Rosario}, {Rosati}, {Salimbeni}, {Scarlata}, {Siana}, {Simard}, {Smidt}, {Somerville}, {Spinrad},
  {Straughn}, {Strolger}, {Telford}, {Teplitz}, {Trump}, {van der Wel}, {Villforth}, {Wechsler}, {Weiner}, {Wiklind}, {Wild}, {Wilson}, {Wuyts}, {Yan}, \& {Yun}}]{Grogin2011}
{Grogin}, N.~A., {Kocevski}, D.~D., {Faber}, S.~M., {et~al.} 2011, \bibinfo{title}{{CANDELS: The Cosmic Assembly Near-infrared Deep Extragalactic Legacy Survey},} \apjs, 197, 35, \dodoi{10.1088/0067-0049/197/2/35}

% type= article
\bibitem[{R. {Gr{\"u}tzbauch} {et~al.}(2011){Gr{\"u}tzbauch}, {Conselice}, {Bauer}, {Bluck}, {Chuter}, {Buitrago}, {Mortlock}, {Weinzirl}, \& {Jogee}}]{Grutzbauch2011}
{Gr{\"u}tzbauch}, R., {Conselice}, C.~J., {Bauer}, A.~E., {et~al.} 2011, \bibinfo{title}{{The relationship between star formation rates, local density and stellar mass up to z {\ensuremath{\sim}} 3 in the GOODS NICMOS Survey},} \mnras, 418, 938, \dodoi{10.1111/j.1365-2966.2011.19559.x}

% type= article
\bibitem[{J.~E. {Gunn} \& J.~R. {Gott}(1972){Gunn} \& {Gott}}]{GunnGott1972}
{Gunn}, J.~E., \& {Gott}, III, J.~R. 1972, \bibinfo{title}{{On the Infall of Matter Into Clusters of Galaxies and Some Effects on Their Evolution},} \apj, 176, 1, \dodoi{10.1086/151605}

% type= article
\bibitem[{S. {Harish} {et~al.}(2025){Harish}, {Kartaltepe}, {Liu}, {Koekemoer}, {Casey}, {Franco}, {Akins}, {Ilbert}, {Shuntov}, {Drakos}, {Engesser}, {Faisst}, {Gozaliasl}, {Martin}, {Hirschmann}, {Kokorev}, {Lambrides}, {McCracken}, {McKinney}, {Paquereau}, {Rhodes}, \& {Robertson}}]{Harish2025}
{Harish}, S., {Kartaltepe}, J.~S., {Liu}, D., {et~al.} 2025, \bibinfo{title}{{COSMOS-Web: MIRI Data Reduction and Number Counts at 7.7 {\ensuremath{\mu}}m Using JWST},} \apj, 992, 45, \dodoi{10.3847/1538-4357/adfa1e}

% type= article
\bibitem[{H. {Hatamnia} {et~al.}(2026){Hatamnia}, {Mobasher}, {Taamoli}, {Kartaltepe}, {Casey}, {Akins}, {Brinch}, {Chartab}, {Drakos}, {Faisst}, {Finkelstein}, {Franco}, {Giddings}, {Gozaliasl}, {Hadi}, {Haghjoo}, {Harish}, {Ilbert}, {Jablonka}, {Jin}, {Khostovan}, {Koekemoer}, {Laishram}, {Liu}, {Maturi}, {McCracken}, {Martin}, {Moscardini}, {Scognamiglio}, {Shuntov}, {Toni}, {de la Vega}, {Weaver}, \& {Yang}}]{Hatamnia2026}
{Hatamnia}, H., {Mobasher}, B., {Taamoli}, S., {et~al.} 2026, \bibinfo{title}{{Large-scale Structure in COSMOS-Web: Tracing Galaxy Evolution in the Cosmic Web up to z {\ensuremath{\sim}} 7 with the Largest JWST Survey},} \apj, 1002, 192, \dodoi{10.3847/1538-4357/ae5bac}

% type= article
\bibitem[{N.~K. {Hine} {et~al.}(2016){Hine}, {Geach}, {Alexander}, {Lehmer}, {Chapman}, \& {Matsuda}}]{Hine2016}
{Hine}, N.~K., {Geach}, J.~E., {Alexander}, D.~M., {et~al.} 2016, \bibinfo{title}{{An enhanced merger fraction within the galaxy population of the SSA22 protocluster at z = 3.1},} \mnras, 455, 2363, \dodoi{10.1093/mnras/stv2448}

% type= article
\bibitem[{O. {Ilbert} {et~al.}(2013){Ilbert}, {McCracken}, {Le F{\`e}vre}, {Capak}, {Dunlop}, {Karim}, {Renzini}, {Caputi}, {Boissier}, {Arnouts}, {Aussel}, {Comparat}, {Guo}, {Hudelot}, {Kartaltepe}, {Kneib}, {Krogager}, {Le Floc'h}, {Lilly}, {Mellier}, {Milvang-Jensen}, {Moutard}, {Onodera}, {Richard}, {Salvato}, {Sanders}, {Scoville}, {Silverman}, {Taniguchi}, {Tasca}, {Thomas}, {Toft}, {Tresse}, {Vergani}, {Wolk}, \& {Zirm}}]{Ilbert2013}
{Ilbert}, O., {McCracken}, H.~J., {Le F{\`e}vre}, O., {et~al.} 2013, \bibinfo{title}{{Mass assembly in quiescent and star-forming galaxies since z $\simeq$ 4 from UltraVISTA},} \aap, 556, A55, \dodoi{10.1051/0004-6361/201321100}

% type= article
\bibitem[{B. {Jego} {et~al.}(2026{\natexlab{a}}){Jego}, {Kraljic}, {B{\'e}thermin}, \& {Dav{\'e}}}]{Jego2026a}
{Jego}, B., {Kraljic}, K., {B{\'e}thermin}, M., \& {Dav{\'e}}, R. 2026{\natexlab{a}}, \bibinfo{title}{{Star-forming galaxies in the cosmic web in the last 11 Gyr},} \aap, 706, A150, \dodoi{10.1051/0004-6361/202557368}

% type= article
\bibitem[{B. {Jego} {et~al.}(2026{\natexlab{b}}){Jego}, {B{\'e}thermin}, {Kraljic}, {Laigle}, {Wang}, {La Marca}, {Ilbert}, {Akins}, {Casey}, {Leroy}, {Hadi}, {Kartaltepe}, {Koekemoer}, {McCracken}, {Paquereau}, {Rhodes}, {Robertson}, {Shuntov}, {Toni}, \& {Xu}}]{Jego2026b}
{Jego}, B., {B{\'e}thermin}, M., {Kraljic}, K., {et~al.} 2026{\natexlab{b}}, \bibinfo{title}{{The impact of cosmic filaments on starburst galaxies across cosmic times},} \aap, 711, A303, \dodoi{10.1051/0004-6361/202659601}

% type= article
\bibitem[{G. {Kauffmann} {et~al.}(2004){Kauffmann}, {White}, {Heckman}, {M{\'e}nard}, {Brinchmann}, {Charlot}, {Tremonti}, \& {Brinkmann}}]{Kauffmann2004}
{Kauffmann}, G., {White}, S. D.~M., {Heckman}, T.~M., {et~al.} 2004, \bibinfo{title}{{The environmental dependence of the relations between stellar mass, structure, star formation and nuclear activity in galaxies},} \mnras, 353, 713, \dodoi{10.1111/j.1365-2966.2004.08117.x}

% type= article
\bibitem[{D. Kere{\v s} {et~al.}(2005)Kere{\v s}, Katz, Weinberg, \& Dav{\'e}}]{Keres2005}
Kere{\v s}, D., Katz, N., Weinberg, D.~H., \& Dav{\'e}, R. 2005, \bibinfo{title}{How Do Galaxies Get Their Gas?} Monthly Notices of the Royal Astronomical Society, 363, 2, \dodoi{10.1111/j.1365-2966.2005.09451.x}

% type= article
\bibitem[{U. {Keshet} {et~al.}(2017){Keshet}, {Kushnir}, {Loeb}, \& {Waxman}}]{Keshet2017}
{Keshet}, U., {Kushnir}, D., {Loeb}, A., \& {Waxman}, E. 2017, \bibinfo{title}{{Preliminary Evidence for a Virial Shock around the Coma Galaxy Cluster},} \apj, 845, 24, \dodoi{10.3847/1538-4357/aa794b}

% type= article
\bibitem[{A.~M. {Koekemoer} {et~al.}(2011){Koekemoer}, {Faber}, {Ferguson}, {Grogin}, {Kocevski}, {Koo}, {Lai}, {Lotz}, {Lucas}, {McGrath}, {Ogaz}, {Rajan}, {Riess}, {Rodney}, {Strolger}, {Casertano}, {Castellano}, {Dahlen}, {Dickinson}, {Dolch}, {Fontana}, {Giavalisco}, {Grazian}, {Guo}, {Hathi}, {Huang}, {van der Wel}, {Yan}, {Acquaviva}, {Alexander}, {Almaini}, {Ashby}, {Barden}, {Bell}, {Bournaud}, {Brown}, {Caputi}, {Cassata}, {Challis}, {Chary}, {Cheung}, {Cirasuolo}, {Conselice}, {Roshan Cooray}, {Croton}, {Daddi}, {Dav{\'e}}, {de Mello}, {de Ravel}, {Dekel}, {Donley}, {Dunlop}, {Dutton}, {Elbaz}, {Fazio}, {Filippenko}, {Finkelstein}, {Frazer}, {Gardner}, {Garnavich}, {Gawiser}, {Gruetzbauch}, {Hartley}, {H{\"a}ussler}, {Herrington}, {Hopkins}, {Huang}, {Jha}, {Johnson}, {Kartaltepe}, {Khostovan}, {Kirshner}, {Lani}, {Lee}, {Li}, {Madau}, {McCarthy}, {McIntosh}, {McLure}, {McPartland}, {Mobasher}, {Moreira}, {Mortlock}, {Moustakas}, {Mozena}, {Nandra}, {Newman}, {Nielsen}, {Niemi}, {Noeske},
  {Papovich}, {Pentericci}, {Pope}, {Primack}, {Ravindranath}, {Reddy}, {Renzini}, {Rix}, {Robaina}, {Rosario}, {Rosati}, {Salimbeni}, {Scarlata}, {Siana}, {Simard}, {Smidt}, {Snyder}, {Somerville}, {Spinrad}, {Straughn}, {Telford}, {Teplitz}, {Trump}, {Vargas}, {Villforth}, {Wagner}, {Wandro}, {Wechsler}, {Weiner}, {Wiklind}, {Wild}, {Wilson}, {Wuyts}, \& {Yun}}]{Koekemoer2011}
{Koekemoer}, A.~M., {Faber}, S.~M., {Ferguson}, H.~C., {et~al.} 2011, \bibinfo{title}{{CANDELS: The Cosmic Assembly Near-infrared Deep Extragalactic Legacy Survey{\textemdash}The Hubble Space Telescope Observations, Imaging Data Products, and Mosaics},} \apjs, 197, 36, \dodoi{10.1088/0067-0049/197/2/36}

% type= article
\bibitem[{C. Laigle {et~al.}(2016)Laigle, McCracken, Ilbert, Hsieh, Davidzon, Capak, Hasinger, Silverman, Pichon, Coupon, Aussel, Borgne, Caputi, Cassata, Chang, Civano, Dunlop, Fynbo, Kartaltepe, Koekemoer, F{\`{e}}vre, Floc'h, Leauthaud, Lilly, Lin, Marchesi, Milvang-Jensen, Salvato, Sanders, Scoville, Smolcic, Stockmann, Taniguchi, Tasca, Toft, Vaccari, \& Zabl}]{Laigle2016}
Laigle, C., McCracken, H.~J., Ilbert, O., {et~al.} 2016, \bibinfo{title}{{THE} {COSMOS}2015 {CATALOG}: {EXPLORING} {THE} 1 {\&}lt$\mathsemicolon$ $\less$i$\greater$z$\less$/i$\greater$ {\&}lt$\mathsemicolon$ 6 {UNIVERSE} {WITH} {HALF} A {MILLION} {GALAXIES},} The Astrophysical Journal Supplement Series, 224, 24, \dodoi{10.3847/0067-0049/224/2/24}

% type= article
\bibitem[{R. {Laishram} {et~al.}(2024){Laishram}, {Kodama}, {Morishita}, {Faisst}, {Koyama}, \& {Yamamoto}}]{Laishram2024}
{Laishram}, R., {Kodama}, T., {Morishita}, T., {et~al.} 2024, \bibinfo{title}{{Insights into Galaxy Morphology and Star Formation: Unveiling Filamentary Structures around an Extreme Overdensity at z {\ensuremath{\sim}} 1.5 Traced by [O II] Emitters},} \apjl, 964, L33, \dodoi{10.3847/2041-8213/ad3238}

% type= article
\bibitem[{R. {Laishram} {et~al.}(2026){Laishram}, {Koyama}, {Kusakabe}, {Kikuta}, {Shimizu}, \& {Kodama}}]{Laishram2026}
{Laishram}, R., {Koyama}, Y., {Kusakabe}, H., {et~al.} 2026, \bibinfo{title}{{Discovery of a z $\simeq$ 4.9 Ly{\ensuremath{\alpha}} Emitter Protocluster: Wavelength-dependent Environmental Effects on Galaxy Structure},} \apjl, 1002, L25, \dodoi{10.3847/2041-8213/ae5824}

% type= article
\bibitem[{B.~C. {Lemaux} {et~al.}(2022){Lemaux}, {Cucciati}, {Le F{\`e}vre}, {Zamorani}, {Lubin}, {Hathi}, {Ilbert}, {Pelliccia}, {Amor{\'\i}n}, {Bardelli}, {Cassata}, {Gal}, {Garilli}, {Guaita}, {Giavalisco}, {Hung}, {Koekemoer}, {Maccagni}, {Pentericci}, {Ribeiro}, {Schaerer}, {Shah}, {Shen}, {Staab}, {Talia}, {Thomas}, {Tomczak}, {Tresse}, {Vanzella}, {Vergani}, \& {Zucca}}]{Lemaux2022}
{Lemaux}, B.~C., {Cucciati}, O., {Le F{\`e}vre}, O., {et~al.} 2022, \bibinfo{title}{{The VIMOS Ultra Deep Survey: The reversal of the star-formation rate -- density relation at 2 < z < 5},} \aap, 662, A33, \dodoi{10.1051/0004-6361/202039346}

% type= article
\bibitem[{P.~A.~A. {Lopes} {et~al.}(2024){Lopes}, {Ribeiro}, \& {Brambila}}]{Lopes2024}
{Lopes}, P. A.~A., {Ribeiro}, A. L.~B., \& {Brambila}, D. 2024, \bibinfo{title}{{The role of groups in galaxy evolution: compelling evidence of pre-processing out to the turnaround radius of clusters},} \mnras, 527, L19, \dodoi{10.1093/mnrasl/slad134}

% type= article
\bibitem[{N. {Malavasi} {et~al.}(2016){Malavasi}, {Pozzetti}, {Cucciati}, {Bardelli}, \& {Cimatti}}]{Malavasi2016}
{Malavasi}, N., {Pozzetti}, L., {Cucciati}, O., {Bardelli}, S., \& {Cimatti}, A. 2016, \bibinfo{title}{{Reconstructing the galaxy density field with photometric redshifts. I. Methodology and validation on stellar mass functions},} \aap, 585, A116, \dodoi{10.1051/0004-6361/201526718}

% type= article
\bibitem[{M. {Martig} {et~al.}(2009){Martig}, {Bournaud}, {Teyssier}, \& {Dekel}}]{Martig2009}
{Martig}, M., {Bournaud}, F., {Teyssier}, R., \& {Dekel}, A. 2009, \bibinfo{title}{{Morphological Quenching of Star Formation: Making Early-Type Galaxies Red},} \apj, 707, 250, \dodoi{10.1088/0004-637X/707/1/250}

% type= article
\bibitem[{M. {Maturi} {et~al.}(2019){Maturi}, {Bellagamba}, {Radovich}, {Roncarelli}, {Sereno}, {Moscardini}, {Bardelli}, \& {Puddu}}]{Maturi2019}
{Maturi}, M., {Bellagamba}, F., {Radovich}, M., {et~al.} 2019, \bibinfo{title}{{AMICO galaxy clusters in KiDS-DR3: sample properties and selection function},} \mnras, 485, 498, \dodoi{10.1093/mnras/stz294}

% type= article
\bibitem[{S.~L. {McGee} {et~al.}(2009){McGee}, {Balogh}, {Bower}, {Font}, \& {McCarthy}}]{McGee2009}
{McGee}, S.~L., {Balogh}, M.~L., {Bower}, R.~G., {Font}, A.~S., \& {McCarthy}, I.~G. 2009, \bibinfo{title}{{The accretion of galaxies into groups and clusters},} \mnras, 400, 937, \dodoi{10.1111/j.1365-2966.2009.15507.x}

% type= article
\bibitem[{S.~L. {McGee} {et~al.}(2014){McGee}, {Bower}, \& {Balogh}}]{McGee2014}
{McGee}, S.~L., {Bower}, R.~G., \& {Balogh}, M.~L. 2014, \bibinfo{title}{{Overconsumption, outflows and the quenching of satellite galaxies.},} \mnras, 442, L105, \dodoi{10.1093/mnrasl/slu066}

% type= article
\bibitem[{B. {Moore} {et~al.}(1996){Moore}, {Katz}, {Lake}, {Dressler}, \& {Oemler}}]{Moore1996}
{Moore}, B., {Katz}, N., {Lake}, G., {Dressler}, A., \& {Oemler}, A. 1996, \bibinfo{title}{{Galaxy harassment and the evolution of clusters of galaxies},} \nat, 379, 613, \dodoi{10.1038/379613a0}

% type= article
\bibitem[{B. {Moore} {et~al.}(1999){Moore}, {Lake}, {Quinn}, \& {Stadel}}]{Moore1999}
{Moore}, B., {Lake}, G., {Quinn}, T., \& {Stadel}, J. 1999, \bibinfo{title}{{On the survival and destruction of spiral galaxies in clusters},} \mnras, 304, 465, \dodoi{10.1046/j.1365-8711.1999.02345.x}

% type= article
\bibitem[{A. {Muzzin} {et~al.}(2012){Muzzin}, {Wilson}, {Yee}, {Gilbank}, {Hoekstra}, {Demarco}, {Balogh}, {van Dokkum}, {Franx}, {Ellingson}, {Hicks}, {Nantais}, {Noble}, {Lacy}, {Lidman}, {Rettura}, {Surace}, \& {Webb}}]{Muzzin2012}
{Muzzin}, A., {Wilson}, G., {Yee}, H.~K.~C., {et~al.} 2012, \bibinfo{title}{{The Gemini Cluster Astrophysics Spectroscopic Survey (GCLASS): The Role of Environment and Self-regulation in Galaxy Evolution at z \raisebox{-0.5ex}\textasciitilde 1},} \apj, 746, 188, \dodoi{10.1088/0004-637X/746/2/188}

% type= article
\bibitem[{K.~G. {Noeske} {et~al.}(2007){Noeske}, {Weiner}, {Faber}, {Papovich}, {Koo}, {Somerville}, {Bundy}, {Conselice}, {Newman}, {Schiminovich}, {Le Floc'h}, {Coil}, {Rieke}, {Lotz}, {Primack}, {Barmby}, {Cooper}, {Davis}, {Ellis}, {Fazio}, {Guhathakurta}, {Huang}, {Kassin}, {Martin}, {Phillips}, {Rich}, {Small}, {Willmer}, \& {Wilson}}]{Noeske2007}
{Noeske}, K.~G., {Weiner}, B.~J., {Faber}, S.~M., {et~al.} 2007, \bibinfo{title}{{Star Formation in AEGIS Field Galaxies since z=1.1: The Dominance of Gradually Declining Star Formation, and the Main Sequence of Star-forming Galaxies},} \apjl, 660, L43, \dodoi{10.1086/517926}

% type= article
\bibitem[{J.~B. {Oke}(1974){Oke}}]{Oke1974}
{Oke}, J.~B. 1974, \bibinfo{title}{{Absolute Spectral Energy Distributions for White Dwarfs},} \apjs, 27, 21, \dodoi{10.1086/190287}

% type= article
\bibitem[{L. {Paquereau} {et~al.}(2026){Paquereau}, {Laigle}, {McCracken}, {Ilbert}, {Akins}, {Arango-Togo}, {Binh}, {Casey}, {Dubois}, {Franco}, {Gozaliasl}, {Harish}, {Hirschmann}, {Jego}, {Kaminsky}, {Kartaltepe}, {Koekemoer}, {Le Borgne}, {Lewis}, {Liu}, {Magdis}, {McKinney}, {Mercier}, {Moscardini}, {Moutard}, {Rhodes}, {Robertson}, {Sanjaripour}, {Shuntov}, {Toni}, {Trebitsch}, \& {Tresse}}]{Paquereau2026}
{Paquereau}, L., {Laigle}, C., {McCracken}, H.~J., {et~al.} 2026, \bibinfo{title}{{COSMOS-Web: does halo mass alone shape the clustering of star-forming and quiescent galaxies?},} arXiv e-prints, arXiv:2606.31978, \dodoi{10.48550/arXiv.2606.31978}

% type= article
\bibitem[{S.~G. {Patel} {et~al.}(2009){Patel}, {Holden}, {Kelson}, {Illingworth}, \& {Franx}}]{Patel2009}
{Patel}, S.~G., {Holden}, B.~P., {Kelson}, D.~D., {Illingworth}, G.~D., \& {Franx}, M. 2009, \bibinfo{title}{{The Dependence of Star Formation Rates on Stellar Mass and Environment at z \raisebox{-0.5ex}\textasciitilde 0.8},} \apjl, 705, L67, \dodoi{10.1088/0004-637X/705/1/L67}

% type= article
\bibitem[{D.~R. {Patton} {et~al.}(2013){Patton}, {Torrey}, {Ellison}, {Mendel}, \& {Scudder}}]{Patton2013}
{Patton}, D.~R., {Torrey}, P., {Ellison}, S.~L., {Mendel}, J.~T., \& {Scudder}, J.~M. 2013, \bibinfo{title}{{Galaxy pairs in the Sloan Digital Sky Survey - VI. The orbital extent of enhanced star formation in interacting galaxies},} \mnras, 433, L59, \dodoi{10.1093/mnrasl/slt058}

% type= article
\bibitem[{Y. {Peng} {et~al.}(2015){Peng}, {Maiolino}, \& {Cochrane}}]{Peng2015}
{Peng}, Y., {Maiolino}, R., \& {Cochrane}, R. 2015, \bibinfo{title}{{Strangulation as the primary mechanism for shutting down star formation in galaxies},} \nat, 521, 192, \dodoi{10.1038/nature14439}

% type= article
\bibitem[{Y.-j. {Peng} {et~al.}(2010){Peng}, {Lilly}, {Kova{\v{c}}}, {Bolzonella}, {Pozzetti}, {Renzini}, {Zamorani}, {Ilbert}, {Knobel}, {Iovino}, {Maier}, {Cucciati}, {Tasca}, {Carollo}, {Silverman}, {Kampczyk}, {de Ravel}, {Sanders}, {Scoville}, {Contini}, {Mainieri}, {Scodeggio}, {Kneib}, {Le F{\`e}vre}, {Bardelli}, {Bongiorno}, {Caputi}, {Coppa}, {de la Torre}, {Franzetti}, {Garilli}, {Lamareille}, {Le Borgne}, {Le Brun}, {Mignoli}, {Perez Montero}, {Pello}, {Ricciardelli}, {Tanaka}, {Tresse}, {Vergani}, {Welikala}, {Zucca}, {Oesch}, {Abbas}, {Barnes}, {Bordoloi}, {Bottini}, {Cappi}, {Cassata}, {Cimatti}, {Fumana}, {Hasinger}, {Koekemoer}, {Leauthaud}, {Maccagni}, {Marinoni}, {McCracken}, {Memeo}, {Meneux}, {Nair}, {Porciani}, {Presotto}, \& {Scaramella}}]{Peng2010}
{Peng}, Y.-j., {Lilly}, S.~J., {Kova{\v{c}}}, K., {et~al.} 2010, \bibinfo{title}{{Mass and Environment as Drivers of Galaxy Evolution in SDSS and zCOSMOS and the Origin of the Schechter Function},} \apj, 721, 193, \dodoi{10.1088/0004-637X/721/1/193}

% type= article
\bibitem[{J.~M. {Salerno} {et~al.}(2019){Salerno}, {Mart{\'\i}nez}, \& {Muriel}}]{Salerno2019}
{Salerno}, J.~M., {Mart{\'\i}nez}, H.~J., \& {Muriel}, H. 2019, \bibinfo{title}{{Filaments in VIPERS: galaxy quenching in the infalling regions of groups},} \mnras, 484, 2, \dodoi{10.1093/mnras/sty3456}

% type= article
\bibitem[{F. {Sarron} {et~al.}(2019){Sarron}, {Adami}, {Durret}, \& {Laigle}}]{Sarron2019}
{Sarron}, F., {Adami}, C., {Durret}, F., \& {Laigle}, C. 2019, \bibinfo{title}{{Pre-processing of galaxies in cosmic filaments around AMASCFI clusters in the CFHTLS},} \aap, 632, A49, \dodoi{10.1051/0004-6361/201935394}

% type= article
\bibitem[{Z. {Sattari} {et~al.}(2021){Sattari}, {Mobasher}, {Chartab}, {Darvish}, {Shivaei}, {Scoville}, \& {Sobral}}]{Sattari2021}
{Sattari}, Z., {Mobasher}, B., {Chartab}, N., {et~al.} 2021, \bibinfo{title}{{Evidence for Gas-phase Metal Deficiency in Massive Protocluster Galaxies at z {\ensuremath{\sim}}2.2},} \apj, 910, 57, \dodoi{10.3847/1538-4357/abe5a3}

% type= article
\bibitem[{N. {Scoville} {et~al.}(2007{\natexlab{a}}){Scoville}, {Aussel}, {Brusa}, {Capak}, {Carollo}, {Elvis}, {Giavalisco}, {Guzzo}, {Hasinger}, {Impey}, {Kneib}, {LeFevre}, {Lilly}, {Mobasher}, {Renzini}, {Rich}, {Sanders}, {Schinnerer}, {Schminovich}, {Shopbell}, {Taniguchi}, \& {Tyson}}]{Scoville2007}
{Scoville}, N., {Aussel}, H., {Brusa}, M., {et~al.} 2007{\natexlab{a}}, \bibinfo{title}{{The Cosmic Evolution Survey (COSMOS): Overview},} \apjs, 172, 1, \dodoi{10.1086/516585}

% type= article
\bibitem[{N. {Scoville} {et~al.}(2007{\natexlab{b}}){Scoville}, {Aussel}, {Benson}, {Blain}, {Calzetti}, {Capak}, {Ellis}, {El-Zant}, {Finoguenov}, {Giavalisco}, {Guzzo}, {Hasinger}, {Koda}, {Le F{\`e}vre}, {Massey}, {McCracken}, {Mobasher}, {Renzini}, {Rhodes}, {Salvato}, {Sanders}, {Sasaki}, {Schinnerer}, {Sheth}, {Shopbell}, {Taniguchi}, {Taylor}, \& {Thompson}}]{Scoville2007LSS}
{Scoville}, N., {Aussel}, H., {Benson}, A., {et~al.} 2007{\natexlab{b}}, \bibinfo{title}{{Large Structures and Galaxy Evolution in COSMOS at z < 1.1},} \apjs, 172, 150, \dodoi{10.1086/516751}

% type= article
\bibitem[{N. {Scoville} {et~al.}(2013){Scoville}, {Arnouts}, {Aussel}, {Benson}, {Bongiorno}, {Bundy}, {Calvo}, {Capak}, {Carollo}, {Civano}, {Dunlop}, {Elvis}, {Faisst}, {Finoguenov}, {Fu}, {Giavalisco}, {Guo}, {Ilbert}, {Iovino}, {Kajisawa}, {Kartaltepe}, {Leauthaud}, {Le F{\`e}vre}, {LeFloch}, {Lilly}, {Liu}, {Manohar}, {Massey}, {Masters}, {McCracken}, {Mobasher}, {Peng}, {Renzini}, {Rhodes}, {Salvato}, {Sanders}, {Sarvestani}, {Scarlata}, {Schinnerer}, {Sheth}, {Shopbell}, {Smol{\v{c}}i{\'c}}, {Taniguchi}, {Taylor}, {White}, \& {Yan}}]{Scoville2013}
{Scoville}, N., {Arnouts}, S., {Aussel}, H., {et~al.} 2013, \bibinfo{title}{{Evolution of Galaxies and Their Environments at z = 0.1-3 in COSMOS},} \apjs, 206, 3, \dodoi{10.1088/0067-0049/206/1/3}

% type= article
\bibitem[{M. {Shuntov} {et~al.}(2025){Shuntov}, {Akins}, {Paquereau}, {Casey}, {Ilbert}, {Arango-Toro}, {McCracken}, {Franco}, {Harish}, {Kartaltepe}, {Koekemoer}, {Yang}, {Huertas-Company}, {Berman}, {McCleary}, {Toft}, {Gavazzi}, {Achenbach}, {Bertin}, {Brinch}, {Champagne}, {Chartab}, {Drakos}, {Egami}, {Endsley}, {Faisst}, {Fan}, {Flayhart}, {Hartley}, {Hatamnia}, {Gozaliasl}, {Gentile}, {Jermann}, {Jin}, {Kakiichi}, {Khostovan}, {K{\"u}mmel}, {Laigle}, {Laishram}, {Lambrides}, {Liu}, {Lyu}, {Magdis}, {Mobasher}, {Moutard}, {Renzini}, {Rich}, {Sanders}, {Sattari}, {Robertson}, {Schefer}, {Scognamiglio}, {Scoville}, {Silverman}, {Taamoli}, {Trakhtenbrot}, {Valentino}, {Wang}, {Weaver}, \& {Yang}}]{Shuntov2025}
{Shuntov}, M., {Akins}, H.~B., {Paquereau}, L., {et~al.} 2025, \bibinfo{title}{{COSMOS2025: The COSMOS-Web galaxy catalog of photometry, morphology, redshifts, and physical parameters from JWST, HST, and ground-based imaging},} \aap, 704, A339, \dodoi{10.1051/0004-6361/202555799}

% type= article
\bibitem[{J.~S. {Speagle} {et~al.}(2014){Speagle}, {Steinhardt}, {Capak}, \& {Silverman}}]{Speagle2014}
{Speagle}, J.~S., {Steinhardt}, C.~L., {Capak}, P.~L., \& {Silverman}, J.~D. 2014, \bibinfo{title}{{A Highly Consistent Framework for the Evolution of the Star-Forming ``Main Sequence'' from z \raisebox{-0.5ex}\textasciitilde 0-6},} \apjs, 214, 15, \dodoi{10.1088/0067-0049/214/2/15}

% type= article
\bibitem[{V. {Springel} {et~al.}(2005){Springel}, {White}, {Jenkins}, {Frenk}, {Yoshida}, {Gao}, {Navarro}, {Thacker}, {Croton}, {Helly}, {Peacock}, {Cole}, {Thomas}, {Couchman}, {Evrard}, {Colberg}, \& {Pearce}}]{Springel2005}
{Springel}, V., {White}, S. D.~M., {Jenkins}, A., {et~al.} 2005, \bibinfo{title}{{Simulations of the formation, evolution and clustering of galaxies and quasars},} \nat, 435, 629, \dodoi{10.1038/nature03597}

% type= article
\bibitem[{S. {Taamoli} {et~al.}(2024{\natexlab{a}}){Taamoli}, {Mobasher}, {Chartab}, {Darvish}, {Weaver}, {Hemmati}, {Casey}, {Sattari}, {Brammer}, {Capak}, {Ilbert}, {Kartaltepe}, {McCracken}, {Moneti}, {Sanders}, {Scoville}, {Steinhardt}, \& {Toft}}]{Taamoli2024}
{Taamoli}, S., {Mobasher}, B., {Chartab}, N., {et~al.} 2024{\natexlab{a}}, \bibinfo{title}{{Large-scale Structures in COSMOS2020: Evolution of Star Formation Activity in Different Environments at 0.4 < z < 4},} \apj, 966, 18, \dodoi{10.3847/1538-4357/ad32c5}

% type= article
\bibitem[{S. {Taamoli} {et~al.}(2024{\natexlab{b}}){Taamoli}, {Nezhad}, {Mobasher}, {Manesh}, {Chartab}, {Weaver}, {Capak}, {Casey}, {Gozaliasl}, {Heintz}, {Ilbert}, {Kartaltepe}, {McCracken}, {Sanders}, {Scoville}, {Toft}, \& {Watson}}]{Taamoli2025}
{Taamoli}, S., {Nezhad}, N., {Mobasher}, B., {et~al.} 2024{\natexlab{b}}, \bibinfo{title}{{COSMOS2020: Disentangling the Role of Mass and Environment in Star Formation Activity of Galaxies at 0.4 < z < 4},} \apj, 977, 263, \dodoi{10.3847/1538-4357/ad94f3}

% type= article
\bibitem[{S. {Taamoli} {et~al.}(2026){Taamoli}, {Mobasher}, {Hatamnia}, {Chartab}, {Weaver}, {Gozaliasl}, {Koekemoer}, {Casey}, {Kartaltepe}, {Haghjoo}, {Ilbert}, {McCracken}, {Sanders}, {Scoville}, \& {Toft}}]{Taamoli2026}
{Taamoli}, S., {Mobasher}, B., {Hatamnia}, H., {et~al.} 2026, \bibinfo{title}{{The Role of the Cosmic Web in Galaxy Evolution Across 0.4<z<4},} arXiv e-prints, arXiv:2610.07710, \dodoi{10.48550/arXiv.2610.07710}

% type= article
\bibitem[{L.~J. Tacconi {et~al.}(2010)Tacconi, Genzel, Neri, Cox, Cooper, Shapiro, Bolatto, Bouch{\'e}, Bournaud, Burkert, Combes, Comerford, Davis, F{\"o}rster~Schreiber, {Garcia-Burillo}, {Gracia-Carpio}, Lutz, Naab, Omont, Shapley, Sternberg, \& Weiner}]{Tacconi2010}
Tacconi, L.~J., Genzel, R., Neri, R., {et~al.} 2010, \bibinfo{title}{High Molecular Gas Fractions in Normal Massive Star-Forming Galaxies in the Young {{Universe}},} Nature, 463, 781, \dodoi{10.1038/nature08773}

% type= article
\bibitem[{G. {Toni} {et~al.}(2024){Toni}, {Maturi}, {Finoguenov}, {Moscardini}, \& {Castignani}}]{Toni2024}
{Toni}, G., {Maturi}, M., {Finoguenov}, A., {Moscardini}, L., \& {Castignani}, G. 2024, \bibinfo{title}{{AMICO-COSMOS galaxy cluster and group catalogue up to z = 2: Sample properties and X-ray counterparts},} \aap, 687, A56, \dodoi{10.1051/0004-6361/202348832}

% type= article
\bibitem[{G. {Toni} {et~al.}(2025){Toni}, {Gozaliasl}, {Maturi}, {Moscardini}, {Finoguenov}, {Castignani}, {Gentile}, {Virolainen}, {Casey}, {Kartaltepe}, {Akins}, {Allen}, {Arango-Toro}, {Babul}, {Brinch}, {Drakos}, {Faisst}, {Franco}, {Griffiths}, {Harish}, {Hasinger}, {Ilbert}, {Jin}, {Khostovan}, {Koekemoer}, {Korpi-Lagg}, {Larson}, {Lertprasertpong}, {Liu}, {Magdis}, {Massey}, {McCracken}, {McKinney}, {Paquereau}, {Rhodes}, {Robertson}, {Sargent}, {Shuntov}, {Tanaka}, {Taamoli}, {Tempel}, {Toft}, {Vardoulaki}, \& {Yang}}]{Toni2025GG}
{Toni}, G., {Gozaliasl}, G., {Maturi}, M., {et~al.} 2025, \bibinfo{title}{{The COSMOS-Web deep galaxy group catalog up to z = 3.7},} \aap, 697, A197, \dodoi{10.1051/0004-6361/202553759}

% type= article
\bibitem[{G. {Toni} {et~al.}(2026){Toni}, {Maturi}, {Castignani}, {Moscardini}, {Gozaliasl}, {Finoguenov}, {Taamoli}, {Gentile}, {Akins}, {Arango-Toro}, {Casey}, {Drakos}, {Faisst}, {Flayhart}, {Franco}, {Hadi}, {Haghjoo}, {Harish}, {Hatamnia}, {Ilbert}, {Jin}, {Kartaltepe}, {Khostovan}, {Koekemoer}, {Leroy}, {Magdis}, {McCracken}, {McKinney}, {Paquereau}, {Rhodes}, {Rich}, {Robertson}, {Samir}, {Scognamiglio}, {Shamyati}, {Shuntov}, \& {Zavala}}]{Toni2026}
{Toni}, G., {Maturi}, M., {Castignani}, G., {et~al.} 2026, \bibinfo{title}{{COSMOS-Web galaxy groups: Evolution of red sequence and quiescent galaxy fraction},} \aap, 707, A87, \dodoi{10.1051/0004-6361/202557183}

% type= article
\bibitem[{C.~A. {Tremonti} {et~al.}(2004){Tremonti}, {Heckman}, {Kauffmann}, {Brinchmann}, {Charlot}, {White}, {Seibert}, {Peng}, {Schlegel}, {Uomoto}, {Fukugita}, \& {Brinkmann}}]{Tremonti2004}
{Tremonti}, C.~A., {Heckman}, T.~M., {Kauffmann}, G., {et~al.} 2004, \bibinfo{title}{{The Origin of the Mass-Metallicity Relation: Insights from 53,000 Star-forming Galaxies in the Sloan Digital Sky Survey},} \apj, 613, 898, \dodoi{10.1086/423264}

% type= article
\bibitem[{F. {van de Voort} {et~al.}(2017){van de Voort}, {Bah{\'e}}, {Bower}, {Correa}, {Crain}, {Schaye}, \& {Theuns}}]{vandeVoort2017}
{van de Voort}, F., {Bah{\'e}}, Y.~M., {Bower}, R.~G., {et~al.} 2017, \bibinfo{title}{{The environmental dependence of gas accretion on to galaxies: quenching satellites through starvation},} \mnras, 466, 3460, \dodoi{10.1093/mnras/stw3356}

% type= article
\bibitem[{A.~R. {Wetzel} {et~al.}(2013){Wetzel}, {Tinker}, {Conroy}, \& {van den Bosch}}]{Wetzel2013}
{Wetzel}, A.~R., {Tinker}, J.~L., {Conroy}, C., \& {van den Bosch}, F.~C. 2013, \bibinfo{title}{{Galaxy evolution in groups and clusters: satellite star formation histories and quenching time-scales in a hierarchical Universe},} \mnras, 432, 336, \dodoi{10.1093/mnras/stt469}

% type= article
\bibitem[{K.~E. {Whitaker} \& R. {Bezanson}(2026){Whitaker} \& {Bezanson}}]{Whitaker2026}
{Whitaker}, K.~E., \& {Bezanson}, R. 2026, \bibinfo{title}{{Quenching of Star Formation in Massive Galaxies},} \araa, 64, 179, \dodoi{10.1146/annurev-astro-043024-121502}

% type= article
\bibitem[{D.~G. {York} {et~al.}(2000){York}, {Adelman}, {Anderson}, {Anderson}, {Annis}, {Bahcall}, {Bakken}, {Barkhouser}, {Bastian}, {Berman}, {Boroski}, {Bracker}, {Briegel}, {Briggs}, {Brinkmann}, {Brunner}, {Burles}, {Carey}, {Carr}, {Castander}, {Chen}, {Colestock}, {Connolly}, {Crocker}, {Csabai}, {Czarapata}, {Davis}, {Doi}, {Dombeck}, {Eisenstein}, {Ellman}, {Elms}, {Evans}, {Fan}, {Federwitz}, {Fiscelli}, {Friedman}, {Frieman}, {Fukugita}, {Gillespie}, {Gunn}, {Gurbani}, {de Haas}, {Haldeman}, {Harris}, {Hayes}, {Heckman}, {Hennessy}, {Hindsley}, {Holm}, {Holmgren}, {Huang}, {Hull}, {Husby}, {Ichikawa}, {Ichikawa}, {Ivezi{\'c}}, {Kent}, {Kim}, {Kinney}, {Klaene}, {Kleinman}, {Kleinman}, {Knapp}, {Korienek}, {Kron}, {Kunszt}, {Lamb}, {Lee}, {Leger}, {Limmongkol}, {Lindenmeyer}, {Long}, {Loomis}, {Loveday}, {Lucinio}, {Lupton}, {MacKinnon}, {Mannery}, {Mantsch}, {Margon}, {McGehee}, {McKay}, {Meiksin}, {Merelli}, {Monet}, {Munn}, {Narayanan}, {Nash}, {Neilsen}, {Neswold}, {Newberg}, {Nichol},
  {Nicinski}, {Nonino}, {Okada}, {Okamura}, {Ostriker}, {Owen}, {Pauls}, {Peoples}, {Peterson}, {Petravick}, {Pier}, {Pope}, {Pordes}, {Prosapio}, {Rechenmacher}, {Quinn}, {Richards}, {Richmond}, {Rivetta}, {Rockosi}, {Ruthmansdorfer}, {Sandford}, {Schlegel}, {Schneider}, {Sekiguchi}, {Sergey}, {Shimasaku}, {Siegmund}, {Smee}, {Smith}, {Snedden}, {Stone}, {Stoughton}, {Strauss}, {Stubbs}, {SubbaRao}, {Szalay}, {Szapudi}, {Szokoly}, {Thakar}, {Tremonti}, {Tucker}, {Uomoto}, {Vanden Berk}, {Vogeley}, {Waddell}, {Wang}, {Watanabe}, {Weinberg}, {Yanny}, {Yasuda}, \& {SDSS Collaboration}}]{York2000}
{York}, D.~G., {Adelman}, J., {Anderson}, Jr., J.~E., {et~al.} 2000, \bibinfo{title}{{The Sloan Digital Sky Survey: Technical Summary},} \aj, 120, 1579, \dodoi{10.1086/301513}

% type= article
\bibitem[{Y.~B. {Zel'dovich}(1970){Zel'dovich}}]{Zeldovich1970}
{Zel'dovich}, Y.~B. 1970, \bibinfo{title}{{Gravitational instability: An approximate theory for large density perturbations.},} \aap, 5, 84

\end{thebibliography}
\bibliographystyle{aasjournalv7}

\clearpage
\suppressAffiliationsfalse
\allauthors

\end{document}